\documentclass[preprint,12pt]{elsarticle}
\usepackage[T1]{fontenc}
\usepackage{lmodern,amsmath,amssymb,booktabs,graphicx,bm,multirow,siunitx,array}
\usepackage{tikz}\usetikzlibrary{positioning,arrows.meta,fit,backgrounds}
\usepackage{xurl}
\usepackage[hidelinks]{hyperref}
\usepackage{microtype}
\usepackage{xcolor}
\newcommand{\rev}[1]{{\color{blue}#1}}
\usepackage{placeins}
\graphicspath{{figs/}{uq7/figs/}}
\newcommand{\dd}{\mathbf d}
\newcommand{\xib}{\boldsymbol\xi}
\newcommand{\E}{\mathbb E}
\newcommand{\fitbox}[1]{\resizebox{\ifdim\width>\linewidth\linewidth\else\width\fi}{!}{#1}}
\biboptions{sort&compress}

\begin{document}
\begin{frontmatter}
\title{Uncertainty-embedded optimization of operating points for safety-constrained energy systems }
\author[uw]{Zikang Yao\texorpdfstring{\corref{cor1}}{}}
\author[uw]{Eugene Yee}
\author[uw]{Fue-Sang Lien}
\cortext[cor1]{Corresponding author. Email: z24yao@uwaterloo.ca}
\affiliation[uw]{
  organization={Department of Mechanical and Mechatronics Engineering, University of Waterloo},
  addressline={200 University Avenue West},
  city={Waterloo},
  state={Ontario},
  postcode={N2L 3G1},
  country={Canada}
}
\journal{Energy Conversion and Management}

\begin{highlights}
\item A framework decides where to operate and what to measure under epistemic uncertainty
\item Deterministic optimum exceeds the outlet limit in 48\% of cases, robust one in 6.3\%
\item Shadow prices show which limit governs: 0.18\,pt/K (outlet), 0.11\,pt/K (fuel)
\item The governing limit, not the variance share, decides which parameter to measure
\item Heat-transfer data are worth up to 0.76 pt and flag the unfavourable 10\% of outcomes
\end{highlights}

\begin{abstract}
The operating point of an advanced reactor fixes both the electricity it delivers and its margin to safety limits. When the operating point is optimized at nominal values of uncertain parameters, the optimum typically lies on an active safety limit, which the real plant may then exceed; when it is set with bounding parameter values, output is given up that the actual uncertainty may not justify. This study develops an optimization framework that propagates uncertainty at every candidate operating point and uses the evaluated designs to identify which limit governs and which measurement is worth making first. An emulator of the complete coupled transient allows NSGA-II to evaluate each candidate under parameter, control and emulator uncertainty. The framework is demonstrated on a supercritical CO$_2$-cooled micro modular reactor subject to an unprotected reactivity insertion. At a 650~$^{\circ}$C core-outlet temperature limit, the deterministic optimum exceeds the limit in 48.0\% of realizations, whereas the robust optimum exceeds it in 6.3\%, gives up only 1.2\% of the net shaft power of the deterministic optimum, and still delivers 0.35~MW (2.91~GWh per module per year) more than the reference operating point without any hardware change. Variance shares do not identify the most valuable measurement: the film coefficient explains over 93\% of the fuel and cladding peak-temperature variance, yet resolving it is worth only 0.02 efficiency points while the outlet temperature limit governs, whereas a start-up test of the temperature coefficient is worth 0.37 points (1.11~GWh per year at rated thermal power). Once a cladding temperature limit governs, heat-transfer data become the most valuable measurement, worth up to 0.76 points. The framework thus turns the choice of an operating point and of the next measurement into a single quantified decision expressed in the output the plant delivers.
\end{abstract}

\begin{keyword}
robust optimization \sep value of information \sep epistemic uncertainty \sep NSGA-II \sep Gaussian process emulator \sep supercritical CO$_2$ \sep micro modular reactor
\end{keyword}
\end{frontmatter}

\section*{Nomenclature}
{\small
\setlength{\tabcolsep}{4pt}\noindent
\begin{tabular}{@{}>{\raggedright\arraybackslash}p{.12\linewidth}>{\raggedright\arraybackslash}p{.33\linewidth}>{\raggedright\arraybackslash}p{.15\linewidth}>{\raggedright\arraybackslash}p{.32\linewidth}@{}}
\multicolumn{2}{@{}l}{\textit{Decisions and uncertain inputs}} & \multicolumn{2}{l}{\textit{Responses and statistics}}\\
$\omega$ & shaft speed / 20\,200\,rpm & $\eta_0$ & net shaft efficiency (\%)\\
$\dot m_2$ & secondary-loop flow (kg/s) & $W_0$ & net shaft power (MW)\\
$p_{\rm in}$ & compressor-inlet pressure (MPa) & $P_0$ & critical initial power (MW)\\
$\dd$ & decision vector $(\omega,\dot m_2,p_{\rm in})$ & $T_{\rm pk}$ & core-outlet temperature peak ($^\circ$C)\\
$f_h$ & film-coefficient multiplier & $T_{f,\rm pk}$, $T_{w,\rm pk}$ & fuel, cladding cell peaks ($^\circ$C)\\
$f_f$, $f_c$ & fuel, coolant coefficient multipliers & $p_{\rm pk}$ & compressor-discharge total pressure peak (MPa)\\
$\xib$ & $(f_h,f_f,f_c)$ & $T_{\rm ci}$ & compressor-inlet temperature ($^\circ$C)\\
$\mathbf e$ & control error & $\Delta T_{\rm pc}$ & margin to pseudo-critical temperature (K)\\
$\bm\varepsilon$ & emulator error & $\E[\cdot]$, $Q_\alpha[\cdot]$ & mean, $\alpha$-quantile over $\mathbf z$\\
$\mathbf z$ & $(\xib,\mathbf e,\bm\varepsilon)$ & $L_k$ & limit on response $k$\\
\multicolumn{2}{@{}l}{\textit{Kinetics and heat transfer}} & $\eta^*(\mathbf L)$ & best robust efficiency (\%)\\
$n$, $C_i$ & power, precursor concentrations & 
$\mu_k$ & shadow price $\partial\eta^*/\partial L_k$ (pt/K) \\
$\beta_i$, $\lambda_i$, $\Lambda$ & delayed-neutron data, generation time & EVPPI & expected value of partial perfect\\
$\alpha_f$, $\alpha_c$, $\alpha_r$ & fuel, coolant, radial coefficients (pcm/K) & & information (efficiency points)\\
$h$ & fuel-to-coolant film coefficient & CRN & common random numbers\\
\end{tabular}}

\section{Introduction}\label{sec:intro}
Global electricity demand grew by 3\% in 2025, increasing the need for reliable, low-carbon electricity supplies \cite{iea2026}. For an advanced reactor, the output available from a given design depends on how it can be operated within thermal and pressure limits. The operating point sets both the efficiency of normal power conversion and the initial conditions from which an accident would develop. Yet engineers must compare candidate settings while fuel and cladding qualification is still under way and plant-specific values of reactivity feedback and heat-transfer coefficients remain uncertain \cite{nrc2022nureg2246,wang2021feedback,huang2016sco2}. These uncertainties can narrow with experimental evidence \cite{derkiureghian2009}, but the facilities and test programmes needed to obtain that evidence take time and resources \cite{nea2025roadmap}. Designers must therefore decide how to operate with the information available and which measurement would most improve that decision.

A deterministic optimization compares operating settings using nominal parameter values (one fixed value for each uncertain parameter, with no uncertainty propagation in this calculation). A setting that maximizes efficiency and meets a temperature limit under those assumptions may exceed the same limit for other plausible values of the feedback or heat-transfer coefficients, whereas a larger margin reduces that exposure but forgoes output over the operating life of the plant. The economic weight of a small margin is familiar from the measurement uncertainty recapture process of the U.S. Nuclear Regulatory Commission, which permits a thermal power increase of less than 2\% when better measurements support a more accurate estimate of reactor power \cite{nrc2002mur}. For an advanced design, the corresponding quantities are the cost of a required reliability, the worth of each kelvin of a limit and the worth of a measurement before it is made, all expressed in the same unit as the output.

Reactor--cycle studies have established how operating conditions affect transient temperatures and pressures, where safety limits are approached, and how control decisions affect off-design performance \cite{ding2022,liu2023,liu2024,lu2026leakage}. At the design stage, surrogate-assisted optimization has quantified trade-offs among system mass, thermal efficiency and specific work in compact nuclear Brayton systems \cite{shen2026cycle}. Nuclear thermal-hydraulic studies have used uncertainty quantification (UQ) to identify combinations of inputs that produce severe responses \cite{marrel2022}, to couple experimental data with the optimization of reactor and component design specifications \cite{heo2013uq}, and to consider accident response when optimizing core geometry \cite{atkinson2021dloca}. Together, these studies show that the operating point and the accident response cannot be separated, and that the parameters controlling the response are uncertain.

Two established ways of using this uncertainty point in different directions. Variance-based sensitivity analysis \cite{sobol2001,saltelli2010} ranks a parameter by the share of the response variance it causes and, read as a measurement priority, directs testing to the parameter with the largest share. Decision-theoretic value of information \cite{felli1998,oakley2009,strong2014} instead ranks a measurement by what the operator could do differently after learning the value. The two rankings disagree whenever the response with the largest spread is not the one that limits the operating decision: a parameter can explain much of the variation in fuel temperature while having little effect on the decision if the coolant outlet temperature limits efficiency. Robust design optimization, which evaluates each candidate design over the whole range of its uncertain inputs and requires, for example, that the 95th percentile of a response stays below its limit instead of checking the limit only at nominal inputs \cite{beyer2007,moustapha2019}, resolves part of this problem in other fields, but to our knowledge it has not been applied to the operating point of a reactor with the measurement decision attached.

In nuclear safety analysis, parameter uncertainty is conventionally handled in one of two ways: conservative (bounding) analyses, in which unfavourable parameter values are combined deliberately, and best-estimate-plus-uncertainty (BEPU) analyses, in which a system code is run with sampled inputs and a 95th-percentile figure of merit is bounded with 95\% confidence by order statistics \cite{Wilks1941,IAEA_SRS52}. Both approaches assess an operating point that has already been chosen. Neither searches over operating points, and neither indicates which measurement would most improve that choice. The framework developed here uses the same 95th-percentile criterion, but inside the search itself.

Despite this progress, choosing the operating point and the next measurement from one uncertainty analysis remains a significant challenge, for two reasons. Firstly, once the hardware is fixed, evaluating the probability of exceeding a limit at a previously selected operating point answers only part of the operating question, because the search itself needs to know how that probability changes with the settings, and a direct implementation would require many coupled transient simulations for every candidate and further searches for every possible measurement outcome. Secondly, the choice of measurement depends on which limit constrains the settings, so it cannot be read from variance shares, and it must be evaluated under the reliability requirement that the operator has to meet for the plant at hand.

This study incorporates UQ into the system-level search for an operating point. For each candidate setting, the optimizer seeks a higher mean net shaft efficiency and lower 95th percentiles of the peak coolant-outlet and fuel temperatures, with uncertainty in physical parameters, control settings and surrogate predictions propagated at every candidate. To make this affordable, we use principal component analysis and Gaussian process regression (PCA--GPR) to reconstruct transient histories, and separate Gaussian process models to predict scalar responses, including efficiency and peak fuel and cladding temperatures.
The optimizer uses these predictions to compare operating settings. Screening the evaluated settings under different temperature limits then identifies which limit governs attainable efficiency. We then select the operating point again for each possible measurement outcome to estimate the efficiency gain available from resolving a particular uncertainty. At the original setting, we also identify the measurement outcomes associated with the highest probability of exceeding a limit. All of these quantities are expressed in points of net shaft efficiency, so that reliability, limits and measurements can be compared with each other and with their costs.

We demonstrate the method on a 36.18-MW$_{\mathrm{th}}$ supercritical CO$_2$-cooled micro modular reactor (MMR) \cite{yu2015mmr,ding2022}. The reactor coolant also drives the Brayton cycle, so shaft speed, secondary-loop flow and compressor-inlet pressure affect both net shaft output and the response to an unprotected reactivity insertion. For a core-outlet temperature limit of 650\,$^\circ$C, independent reevaluation gives a modelled exceedance probability of 48.0\% at the operating point selected by deterministic optimization and 6.3\% at the point selected with UQ, compared with a 5\% search target. Relative to the reference operating point, the latter gains 0.35\,MW of mean net shaft power, equivalent to 2.91\,GWh of additional shaft energy per module at 8,322 full-load hours per year. The measurement priority also changes with the governing limit. Resolving uncertainty in the start-up temperature coefficient has the greater value when the outlet limit governs, while resolving heat-transfer uncertainty offers the larger efficiency gain when the cladding limit governs. These exceedance probabilities refer to the outlet limit alone; the probability of exceeding either the outlet or the fuel limit is reported with them in Section~\ref{sec:detrob}. Overall, the study replaces the nominal choice of an operating point, and the variance-based choice of a measurement, by one decision framework whose results are all expressed in the output of the plant.

\section{Coupled reactor--Brayton model and benchmark validation}\label{sec:model}
\subsection{A coupled Flownex--point-kinetics model describes the direct-cycle MMR}
\begin{figure}[tbp]\centering
\fitbox{\begin{tikzpicture}[font=\scriptsize, x=1cm, y=1cm,
  pipe/.style={line width=.9pt, draw=black!75, -{Stealth[length=1.6mm]}},
  hot/.style={pipe, draw=red!65!black}, cold/.style={pipe, draw=blue!60!black},
  halo/.style={preaction={draw=white, line width=3.4pt, -}},
  unit/.style={draw=black!70, line width=.6pt, fill=#1}, unit/.default=black!4,
  lever/.style={text=green!40!black, font=\scriptsize\bfseries}]
\draw[line width=2.2pt, black!55] (-2.6,0) -- (2.6,0); \draw[line width=2.2pt, black!55] (3.6,0) -- (4.05,0);
\draw[unit=blue!8] (-3.6,-.5) -- (-2.6,-.22) -- (-2.6,.22) -- (-3.6,.5) -- cycle; \node at (-3.1,-.75) {compressor};
\draw[unit=red!8] (2.6,-.22) -- (3.6,-.5) -- (3.6,.5) -- (2.6,.22) -- cycle; \node at (3.1,-.75) {turbine};
\draw[unit=white] (4.4,0) circle (.35); \node at (4.4,0) {G};
\node[lever] at (0,-.32) {shaft speed $\omega$};
\draw[unit=orange!20] (-.8,3.3) rectangle (.8,4.3); \node[align=center] at (0,3.8) {\textbf{core}\\36.18\,MW$_{\rm th}$};
\draw[unit] (-1.3,1.3) rectangle (1.3,2.3); \draw[black!45, dashed] (-1.3,1.8) -- (1.3,1.8);
\node[font=\tiny, black!60] at (0,2.42) {recuperator};
\draw[unit=cyan!8] (-4.6,1.65) rectangle (-3.4,2.45); \node at (-4.0,2.05) {precooler};
\draw[cold] (-2.72,.2) -- (-2.72,1.55) -- (-1.3,1.55);                        %
\draw[cold] (1.3,1.55) -- (1.95,1.55) -- (1.95,2.85) -- (0,2.85) -- (0,3.3);    %
\draw[hot] (.8,3.8) -- (2.72,3.8) -- (2.72,.22);                               %
\draw[hot, halo] (3.48,.47) -- (3.48,2.05) -- (1.3,2.05);                      %
\draw[hot] (-1.3,2.05) -- (-3.4,2.05);                                        %
\draw[cold] (-4.0,1.65) -- (-4.0,.3) -- (-3.6,.3);                              %
\draw[line width=.8pt, draw=teal!70!black, -{Stealth[length=1.5mm]}] (-5.6,1.85) -- (-4.6,1.85);
\draw[line width=.8pt, draw=teal!70!black, -{Stealth[length=1.5mm]}] (-4.6,2.25) -- (-5.6,2.25);
\draw[unit=white] (-5.85,1.85) circle (.2); \node[font=\tiny] at (-5.85,1.85) {$\triangleright$};
\draw[unit=teal!8, dashed] (-7.45,1.5) rectangle (-6.15,2.6); \node[align=center, font=\tiny] at (-6.8,2.05) {CO$_2$--air\\cooler};
\draw[line width=.8pt, draw=teal!70!black] (-6.15,2.25) -- (-5.6,2.25); \draw[line width=.8pt, draw=teal!70!black] (-6.15,1.85) -- (-6.05,1.85);
\node[lever, align=center] at (-5.9,1.2) {secondary flow $\dot m_2$};
\node[align=center, font=\tiny, black!60] at (-6.4,2.95) {intermediate CO$_2$ loop\\(45.6\,$^\circ$C, 11\,MPa inlet)};
\node[lever, anchor=east] at (-4.15,.8) {$p_{\rm in}$ (inventory)};
\node[font=\tiny, anchor=east, black!70] at (-4.15,.45) {8.0\,MPa, 60\,$^\circ$C};
\node[font=\tiny, anchor=south, black!70] at (.95,2.88) {386.5\,$^\circ$C};
\node[font=\tiny, anchor=south, black!70] at (1.75,3.85) {550\,$^\circ$C, 19.9\,MPa};
\node[font=\tiny, anchor=west, black!70] at (2.8,2.9) {180\,kg/s};
\end{tikzpicture}}
\caption{Direct-cycle S-CO$_2$ MMR modelled in this study and its three operating levers (green): shaft speed $\omega$, secondary-loop flow $\dot m_2$ and compressor-inlet pressure $p_{\rm in}$. Design-point states from Ding et al.\ \cite{ding2022}. The air cooler is represented by a fixed secondary-side inlet state.}\label{fig:plant}
\end{figure}
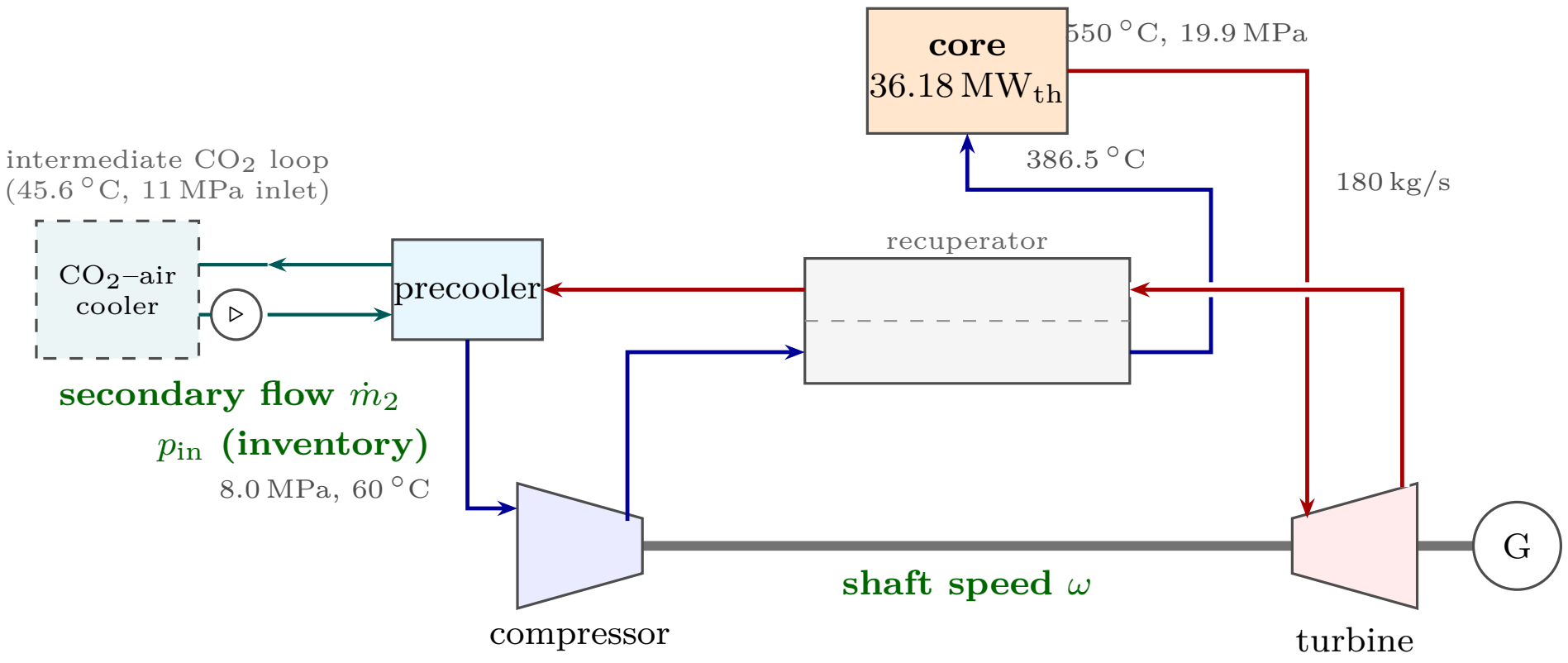

The plant is the KAIST-type direct-cycle MMR described by Ding et al.\ \cite{ding2022}: a 36.18\,MW$_{\rm th}$ gas-cooled fast core whose S-CO$_2$ coolant flows directly through a single-shaft simple recuperated Brayton cycle (compressor, high-pressure recuperator branch, core, turbine, low-pressure recuperator branch and precooler; Fig.~\ref{fig:plant}). At the design point the compressor takes in CO$_2$ at 8.0\,MPa and 60\,$^\circ$C, the core heats 180\,kg/s from 386.5 to 550\,$^\circ$C at 19.9\,MPa, and the net shaft power is about 12.4\,MW. The precooler rejects heat to an intermediate (secondary) CO$_2$ loop, which isolates the primary coolant from the environment and is cooled by ambient air; this dry heat sink allows the plant to be sited without a water source. Three quantities can be set by the operator without hardware changes and are the decisions of this study:
\begin{itemize}
\item the shaft speed $\omega$ (normalized by $N_{\rm ref}=20\,200$\,rpm), which sets the compressor and turbine operating points;
\item the secondary-loop mass flow $\dot m_2$, set by the secondary circulator, which fixes the heat-sink capacity and hence the compressor-inlet temperature;
\item the compressor-inlet pressure $p_{\rm in}$, set by inventory control, which fixes the pressure level of the whole cycle and its distance from the CO$_2$ critical point (7.38\,MPa, 31.0\,$^\circ$C).
\end{itemize}
Together they change the cycle efficiency, the initial core temperature field and the response of the plant to an accident, so the operating point is a safety decision as much as an economic one.

Flownex SE solves the compressible thermal-fluid network using built-in real-gas CO$_2$ property tables, with effective-$UA$ heat-exchanger elements representing the recuperator and precooler. Their two conductance multipliers were tuned once to the design compressor-inlet and core-inlet temperatures (Section~\ref{sec:steady}). The compressor follows a map scaled to the reference speed. The secondary stream enters the precooler at 45.6\,$^\circ$C and 11\,MPa with mass flow $\dot m_2$; the air cooler itself is not modelled, i.e.\ it is assumed to return the secondary CO$_2$ at that state throughout the transient. A pressure anchor fixes $p_{\rm in}$. The network and the core model of the next subsection are coupled explicitly with a time step of 0.1\,s.

The neutronics is modelled by six-group point kinetics,
\begin{equation}
\frac{\mathrm dn}{\mathrm dt}=\frac{\rho-\beta}{\Lambda}\,n+\sum_{i=1}^{6}\lambda_iC_i,\qquad
\frac{\mathrm dC_i}{\mathrm dt}=\frac{\beta_i}{\Lambda}\,n-\lambda_iC_i ,
\end{equation}
with the group constants of Ding et al.\ \cite{ding2022} and $\Lambda=10^{-6}$\,s (Table~\ref{tab:core}). The core is divided into ten axial cells; in each cell $j$ a lumped fuel temperature $T_{f,j}$ and cladding temperature $T_{w,j}$ obey
\begin{equation}
\begin{gathered}
C_f\frac{\mathrm dT_{f,j}}{\mathrm dt}=\frac{P_0\,n}{10}-G_{fw}(T_{f,j}-T_{w,j}),\\
C_w\frac{\mathrm dT_{w,j}}{\mathrm dt}=G_{fw}(T_{f,j}-T_{w,j})-G_{wc}(T_{w,j}-T_{c,j}),
\end{gathered}
\end{equation}
where $T_{c,j}$ is the Flownex SE coolant temperature of the cell and $C_f$ and $C_w$ are the heat capacities of fuel and cladding. \rev{Every cell receives the same share $P_0 n/10$ of the fission power, i.e.\ the axial power profile is taken as uniform.} Both capacities are multiplied by an effective factor of 0.65, an adopted value with which the benchmark of Section~\ref{sec:bench} was run and which is not varied in the uncertainty analysis. $G_{fw}$ combines the volume-averaged fuel conduction, gap and half-cladding resistances, and $G_{wc}^{-1}=R_w/2+(2\pi r_o L_j h)^{-1}$\rev{, in which $L_j$ is the heated length of cell $j$ summed over the 2286 fuel rods, so that $C_f$, $C_w$, $G_{fw}$ and $G_{wc}$ refer to the whole core,} contains the film coefficient
\begin{equation}
h=f_h\,h_{\rm ref}\,(\dot m/180\ \mathrm{kg\,s^{-1}})^{0.8},\qquad h_{\rm ref}=3000\ \mathrm{W\,m^{-2}K^{-1}},
\end{equation}
updated with the instantaneous core flow $\dot m$. The reported fuel and cladding peak temperatures $T_{f,\rm pk}$ and $T_{w,\rm pk}$ are therefore cell-averaged (not hot-spot) values. The reactivity balance is
\begin{equation}
\begin{gathered}
\rho(t)=\rho_{\rm ext}(t)+\alpha_f\,\overline{\Delta T}_f+\alpha_c\,\overline{\Delta T}_c+\alpha_r\,\Delta T_{\rm in},\\
\alpha_f=-(0.457f_f+0.255),\quad \alpha_c=-0.49f_c,\quad \alpha_r=-0.979\quad[\mathrm{pcm\,K^{-1}}],
\end{gathered}
\label{eq:rho}
\end{equation}
where overbars denote core averages relative to the critical reference state, $-0.255$\,pcm/K is the axial-expansion part of the fuel coefficient and $\alpha_r$ represents radial expansion driven by the core-inlet temperature. The multipliers $f_f$ and $f_c$ act on base values of 0.457 and 0.49~pcm/K\rev{, the fuel- and coolant-temperature coefficients that Ding et al.\ \cite{ding2022} adopted from the neutronics analysis of Yu et al.\ \cite{yu2017mmr}; the expansion coefficients $-0.255$ and $-0.979$~pcm/K are taken from the same source}. The Doppler and coolant coefficients of the benchmark \cite{li2019}, 0.479 and 0.63~pcm/K, correspond to $f_f=1.048$ and $f_c=1.286$, which are the nominal values of this study. The multipliers $f_h$, $f_f$, $f_c$ are the uncertain parameters of Section~\ref{sec:problem}.

For every realization, the steady state at the reference operating point defines the feedback reference temperatures. At any other operating point the initial fission power is solved for zero net feedback, so the initial power $P_0$, the core flow and the initial temperatures are responses of the decisions and not inputs. This assumes that no reactivity control compensates a change of operating point: the control devices stay at the position that makes the reference point critical, and the core power follows the feedback balance. \rev{The case represents operation between adjustments of the control devices, during which the core follows a change on the conversion side through its temperature feedback alone. The rated-power requirement then bounds how far the operating point can be moved without re-positioning them.}

The initiating event follows the TRA-SCR benchmark configuration \cite{li2019}: an external reactivity of 213~pcm is ramped in linearly between 20 and 26~s and held, without scram or inventory control, and the transient is followed to 100~s. In this unprotected event the plant must terminate the excursion on its inherent feedback alone, so the accident peaks depend directly on the feedback coefficients and on the heat transfer from fuel to coolant, which are the least certain quantities in a conceptual design. The 213~pcm insertion corresponds to about 0.30\$ ($\beta = \sum_i \beta_i = 707$~pcm), so the excursion remains well below prompt critical and its course is insensitive to the adopted generation time $\Lambda$. Every run had to pass five acceptance checks: initial reactivity residual below 0.02~pcm, thermal-derivative residual below $10^{-6}$~K/s, bulk inventory change below $10^{-3}$, a clean solver status, and no response peak in the last 10~s of the window.

\subsection{The model reproduces the published steady state and transients}\label{sec:steady}\label{sec:bench}

\begin{table}[t!]\centering\small
\caption{Steady state at the reference operating point (nominal parameters) compared with the KAIST design values of Ding et al.\ \cite{ding2022}. }\label{tab:steady}
\fitbox{\begin{tabular}{lrrr}\toprule
Quantity & Ding et al.\ (KAIST) & This model & Difference \\\midrule
Fission power (MW) & 36.18 & 36.18 & 0 \\
Compressor-inlet pressure (MPa) & 8.00 & 8.00 & 0 \\
Compressor-inlet temperature ($^\circ$C) & 60.00 & 60.00 & 0 \\
Core-inlet temperature ($^\circ$C) & 386.53 & 386.53 & 0 \\
Primary mass flow (kg/s) & 180.00 & 179.97 & $-0.03$ \\
Turbine-inlet temperature ($^\circ$C) & 550.00 & 549.93 & $-0.07$ \\
Turbine-inlet pressure (MPa) & 19.93 & 19.93 & $-0.004$ \\
Turbine-outlet pressure (MPa) & 8.16 & 8.16 & $0.000$ \\
Core-inlet pressure (MPa) & 19.98 & 19.98 & $-0.004$ \\
Turbine power (MW) & 21.75 & 21.62 & $-0.13$ \\
Compressor power (MW) & 9.34 & 9.36 & $+0.02$ \\
Net shaft power (MW) & 12.41 & 12.26 & $-0.15$ ($-1.2$\%) \\
Net shaft efficiency (\%) & 34.30 & 33.89 & $-0.41$ pt \\
\bottomrule\end{tabular}}\end{table}

For the benchmark transient, the nominal steady state provides the initial conditions. Table~\ref{tab:steady} compares that state at the reference operating point ($\omega=1$, $\dot m_2=100$~kg/s, $p_{\rm in}=8.0$~MPa) with the KAIST design values reported by Ding et al.~\cite{ding2022}. Fission power and $p_{\rm in}$ are prescribed and the compressor- and core-inlet temperatures were used to tune the two heat-exchanger multipliers, so these four quantities agree by construction. All other quantities are calculated; mass flow, pressures and turbine-inlet temperature agree to within 0.02\%. The net shaft power is the difference of two larger terms, so small deviations in each are amplified: a 0.13~MW lower turbine power and a 0.02~MW higher compressor power make it 1.2\% lower than the design value and the efficiency 0.41 points lower.

\begin{figure}[t!]\centering
\includegraphics[width=\linewidth]{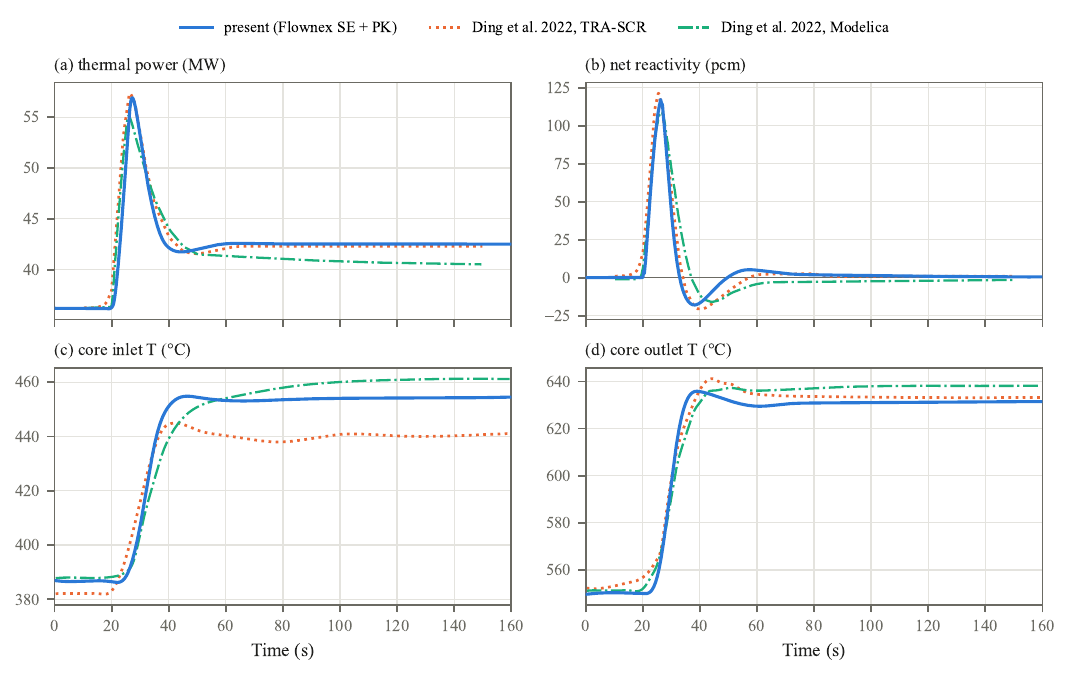}
\caption{Response to the 213~pcm insertion over 0--160~s compared with the TRA-SCR and Modelica results of Ding et al.\ \cite{ding2022}: (a) thermal power, (b) net reactivity, (c) core inlet temperature and (d) core outlet temperature.}\label{fig:long}
\end{figure}

Figure~\ref{fig:long} compares the predicted response to the 213~pcm unprotected reactivity insertion with the published TRA-SCR and Modelica results \cite{li2019,ding2022}. Over the 160~s window the three codes show the same excursion and the same approach to a new, hotter critical state. The thermal power peaks at 56--58~MW and settles at 42.5~MW in the present model, against 42.3~MW in TRA-SCR and about 41~MW in Modelica, and the net reactivity has the same peak and recovery. The core-outlet temperature settles at about 631~$^\circ$C, against about 633 and 638~$^\circ$C. The core-inlet temperature lies between the two reference codes, about 14~$^\circ$C above TRA-SCR. It is not a constrained response, but it drives the radial-expansion feedback of Eq.~(\ref{eq:rho}). \rev{About 5~K of the difference is already present in the initial steady state, which defines the feedback reference; at 100~s the transient rise of the inlet temperature exceeds that of TRA-SCR by about 8~K and falls short of that of Modelica by about 5~K. With $\alpha_r=-0.979$\,pcm/K these differences correspond to about 8 and 5~pcm, or 2--4\% of the inserted reactivity. That the power and the outlet temperature nevertheless agree with the references suggests that these differences are offset by differences in other feedback contributions, so the agreement validates the integral response rather than each feedback contribution individually.} We treat the discrepancy as a model-form limitation of the recuperator representation.

\section{Uncertainty-embedded optimization framework}\label{sec:problem}
\begin{figure}[t!]\centering
\fitbox{\begin{tikzpicture}[
  font=\small,
  stage/.style={draw=black!55, fill=black!3, rounded corners=2pt,
    text width=55mm, minimum height=15mm, inner xsep=3mm, align=center},
  loop/.style={stage, fill=white, minimum height=16mm},
  summary/.style={draw=black!55, fill=black!3, rounded corners=2pt,
    minimum width=139mm, minimum height=12mm, inner xsep=3mm, align=center},
  flow/.style={-{Stealth[length=1.5mm,width=1.1mm]}, draw=black!70, line width=.65pt}]
\node[stage] (model) at (-3.60,0) {\textbf{Coupled model}\\Benchmark comparisons\\[2pt]\rev{\textbf{128 training runs}}};
\node[stage] (surrogates) at (3.60,0) {\textbf{PCA--GPR for transients}\\GPR for scalar responses\\[2pt]\rev{\textbf{held-out peaks $R^2\ge0.993$}}};
\node (optTitle) at (0,-2.20) {\textbf{UQ-based multi-objective optimization}};
\node[loop] (search) at (-3.60,-3.49) {\textbf{Outer loop (NSGA-II)}\\
  Generate candidates\\Rank and retain designs};
\node[loop] (uq) at (3.60,-3.49) {\textbf{Inner loop (forward UQ)}\\
  Evaluate with surrogates\\Estimate means and quantiles};
\node[align=center] (archive) at (0,-4.75) {Robust Pareto front and archive of evaluated designs \rev{(\textbf{120\,900 designs})}};
\begin{scope}[on background layer]
\node[draw=black!55, fill=blue!6, rounded corners=3pt,
  fit=(optTitle)(search)(uq)(archive), inner xsep=3mm, inner ysep=2mm] (optimization) {};
\end{scope}
\node[summary] (analysis) at (0,-6.72) {\textbf{Decision analysis}\\[2pt]
  Governing limits\quad $\cdot$\quad Measurement priorities\quad $\cdot$\quad Residual risk\\[2pt]\rev{\textbf{EVPPI up to 0.76 pt}}};
\draw[flow] (model) -- (surrogates);
\draw[flow, rounded corners=2pt] (surrogates.south) -- ++(0,-5mm) -| (optimization.north);
\draw[flow] ([yshift=2mm]search.east) -- ([yshift=2mm]uq.west);
\draw[flow] ([yshift=-2mm]uq.west) -- ([yshift=-2mm]search.east);
\draw[flow] (optimization.south) -- (analysis.north);
\end{tikzpicture}}
\caption{Methodological framework for UQ-based multi-objective optimization. The inner loop evaluates each candidate under uncertainty using the surrogate models. NSGA-II uses these statistics to update the candidate population. \rev{Bold: one key figure of each step.}}\label{fig:workflow}
\end{figure}
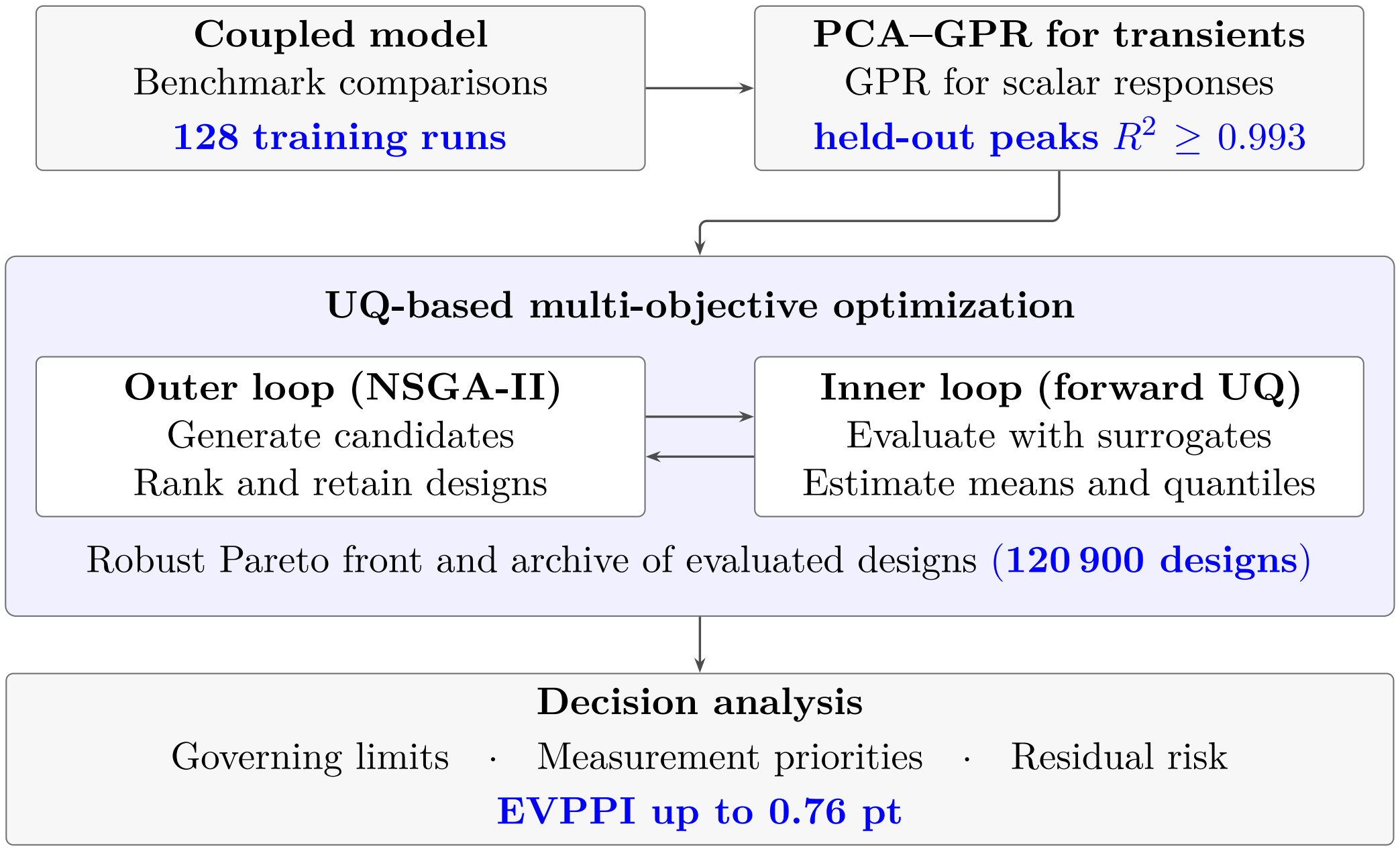

Embedding forward uncertainty quantification in operating-point optimization meets two difficulties. Evaluating the reliability of every candidate requires of the order of $10^7$ coupled transients, which a system code cannot provide, and an optimization for one set of limits must be repeated whenever the limits change. The framework of Fig.~\ref{fig:workflow} addresses both in four steps, starting from the benchmarked model of Section~\ref{sec:model}. First, a joint design over operating levers and uncertain physical parameters trains an emulator of the complete transient and emulators of the scalar responses. Second, a multi-objective search (NSGA-II) evaluates every candidate with a forward propagation of parameter, control and emulator uncertainty, and stores all evaluated designs in an archive. Third, the archive is screened for any set of limits to obtain the governing limits, their shadow prices, the value of each measurement and the residual risk for each measurement outcome. Fourth, independent system-code runs at the selected optima check the emulators at the realizations on which the decisions depend.

\subsection{A chance-constrained problem fixes the operating point before the uncertainty is realized}\label{sec:general}\label{sec:formulation}
Consider a general safety-constrained energy system whose operating point $\dd\in\mathcal D$ must be chosen before the uncertain vector $\mathbf z$ is realized. The coupled physical model maps $(\dd,\mathbf z)$ to a performance metric $\eta(\dd,\mathbf z)$ and safety or operability responses $y_k(\dd,\mathbf z)$ bounded by upper limits $L_k$ ($k=1,\dots,K$), each representing either a transient peak or a steady-state limit. The uncertain vector $\mathbf z=(\xib,\mathbf e,\bm\varepsilon)$ separates measurable epistemic physical parameters $\xib$ from irreducible operational and modeling uncertainties (control tolerances $\mathbf e$ and surrogate prediction errors $\bm\varepsilon$). Denoting the $\alpha$-quantile over $\mathbf z$ by $Q_\alpha[\cdot]$, the pre-measurement robust operating problem is
\begin{equation}
\eta^*(\mathbf L)=\max_{\dd\in\mathcal D}\ \E_{\mathbf z}[\eta]\quad\text{s.t.}\quad Q_{\alpha}[y_k]\le L_k,\quad k=1,\dots,K,
\label{eq:general}
\end{equation}
where each requirement enforces reliability $\alpha$ on response $k$ individually; the probability that any limit is exceeded is evaluated afterwards. A design that meets all requirements is called \emph{admissible}. A requirement that holds with equality at a design is \emph{active}, and a requirement whose limit changes $\eta^*$ when it is relaxed \emph{governs}.

Two properties of Eq.~\eqref{eq:general} are used in the results. First, if a deterministic optimum lies on an active limit, the response is approximately linear in the uncertain inputs over their range, and those inputs (including control and emulator errors) are distributed symmetrically about their nominal values, then the median of the response equals the limit and about half of the realizations exceed it. Second, observing an independent parameter has no decision value if it changes neither the objective nor the responses of the governing requirements, however much variance it causes in responses that retain a margin. Both properties follow from the structure of the problem; the results below quantify how closely they hold for the MMR.

\subsection{The MMR case fixes three levers, three epistemic parameters and six requirements}\label{sec:mmrinst}
For the direct-cycle MMR, the decision vector $\dd=(\omega,\dot m_2,p_{\rm in})$ spans $[0.92,1.02]\times[85,150]~\mathrm{kg/s}\times[7.6,8.8]~\mathrm{MPa}$, covering the operating envelope of Ding et al.\ \cite{ding2022}. Steady-state outputs comprise net shaft efficiency $\eta_0=W_0/P_0$, net shaft power $W_0=W_t-W_c$, critical initial thermal power $P_0$, and compressor-inlet temperature $T_{\rm ci}$. The latter defines the compressor operability margin $\Delta T_{\rm pc}=T_{\rm ci}-T_{\rm pc}(p_{\rm in})$ above the CO$_2$ pseudo-critical temperature $T_{\rm pc}(p_{\rm in})$ evaluated with CoolProp \cite{bell2014} (32.3, 34.7, and 39.0~$^\circ$C at 7.6, 8.0, and 8.8~MPa). Accident responses are the core-outlet coolant peak temperature $T_{\rm pk}$, peak compressor-discharge total pressure $p_{\rm pk}$, cell-averaged fuel and cladding peak temperatures $T_{f,\rm pk}$ and $T_{w,\rm pk}$, and peak fission power. Every peak is extracted over $0\le t\le 100$~s for each realization before evaluating quantiles across realizations; node N2 (compressor discharge) recorded the highest total pressure among all 15 monitored primary-loop nodes at every time step in all 128 training runs.

The epistemic physical parameters $\xib=(f_h,f_f,f_c)$ are modelled using uniform priors defined over the following closed intervals:
\begin{equation}
\begin{gathered}
f_h\in[0.7,1.3],\\
f_f\in\Big[\tfrac{0.479-0.02}{0.457},\tfrac{0.479+0.02}{0.457}\Big],\qquad f_c\in\Big[\tfrac{0.63-0.17}{0.49},\tfrac{0.63+0.17}{0.49}\Big],
\end{gathered}
\end{equation}
so that the film coefficient carries a $\pm30\%$ uncertainty, of the size reported for heat-transfer correlations for supercritical CO$_2$ \cite{gupta2013}, the Doppler coefficient spans $0.479\pm0.02$~pcm/K ($\pm4\%$) and the coolant coefficient $0.63\pm0.17$~pcm/K ($\pm27\%$)\rev{; these half-widths are the uncertainties that Ding et al.\ \cite{ding2022} give for the two coefficients, centred here on the benchmark values}. The nominal benchmark vector $\xib_0=(1,\,0.479/0.457,\,0.63/0.49)$ lies at the midpoint of the prior (Table~\ref{tab:core}; alternative prior shapes and widths are tested in Section~\ref{sec:voi}). Control tolerances perturb the realized operating point to $(\omega+e_\omega,\,\dot m_2(1+e_m),\,p_{\rm in}+e_p)$ with $e_\omega\sim\mathcal U(\pm0.002)$, $e_m\sim\mathcal U(\pm1\%)$, and $e_p\sim\mathcal U(\pm0.05~\mathrm{MPa})$. The decision domain of the robust searches is inset by these tolerances, so that every perturbed evaluation of a robust design remains inside the training range of the surrogates. Additive Gaussian emulator errors $\bm\varepsilon$ have zero mean and response-specific standard deviations equal to the validation RMSEs of Table~\ref{tab:val} (for the transient emulator, the larger of the held-out and the cross-validation value). The errors are drawn independently for each realization. Because emulator error at a fixed design is in practice correlated over nearby inputs, this treatment slightly widens the response distribution rather than shifting it; a fully correlated error of one RMSE would instead shift $Q_{0.95}[T_{\mathrm{pk}}]$ by up to 0.68~K, worth about 0.12 efficiency points at the shadow price described later in the paper.

Admissibility requires five upper-tail bounds at $\alpha=0.95$,
\begin{equation}
\begin{gathered}
Q_{0.95}[T_{\rm pk}]\le L_{\rm out},\quad Q_{0.95}[T_{f,\rm pk}]\le L_{\rm fuel},\quad Q_{0.95}[T_{w,\rm pk}]\le L_{\rm clad},\\
Q_{0.95}[p_{\rm pk}]\le p_{\rm lim},\quad Q_{0.95}[P_0]\le P_{\rm rated},
\end{gathered}
\label{eq:req}
\end{equation}
together with the lower-tail operability bound $Q_{0.05}[\Delta T_{\rm pc}]\ge 10$\,K, where $p_{\rm lim}=23.5$\,MPa and $P_{\rm rated}=36.18$\,MW are fixed while the temperature thresholds $\mathbf L=(L_{\rm out},L_{\rm fuel},L_{\rm clad})$ are swept as scenario requirements. A deterministic baseline evaluates the same problem at the nominal midpoint $\xib_0$ with $\mathbf e=\mathbf 0$ and $\bm\varepsilon=\mathbf 0$ on the full decision domain. Three partial searches include parameter uncertainty only, parameters with control error, and parameters with emulator error (Table~\ref{tab:ablation}).

\subsection{A joint design trains the emulators, and a nested NSGA-II search keeps the limits out of the loop}\label{sec:nsga}
Operating levers and epistemic parameters interact throughout the transient, so both are sampled together. A single scrambled Sobol sequence \cite{owen1998} generates 128 joint Flownex SE simulations across the six-dimensional space of $(\dd,\xib)$, uniform in $1/\dot m_2$ to match the inverse scaling of precooler duty. One set of runs then supports optimization over the whole decision domain, and the sequence can be extended without discarding runs. All 128 simulations passed every acceptance check, with a maximum initial reactivity residual of $9.95\times10^{-3}$~pcm and maximum bulk inventory drift of $3.7\times10^{-4}$ (see Fig.~\ref{fig:doe} in \ref{app:extra}).

Each coupled run produces six synchronized 201-point time histories (fission power, core-inlet and core-outlet temperatures, core mass flow, compressor-discharge total pressure at node N2, and net reactivity). After standardization, this 1206-dimensional output is projected onto 12 principal components, which retain 99.986\% of the variance. Each principal score is modelled by an independent Gaussian process with Gaussian noise and a squared-exponential kernel with one length scale per input (automatic relevance determination, ARD) \cite{rasmussen2006,higdon2008}, trained by maximizing the marginal likelihood. The posterior mean of score $j$, $\hat s_j(\mathbf x)=\mathbf k_j(\mathbf x)^{\mathsf T}\mathbf a_j$, is evaluated in closed form, and the inverse projection reconstructs the complete histories, from which the transient maxima (including $T_{\rm pk}$ and $p_{\rm pk}$) are extracted. Separate Gaussian processes of the same kind (ARD-GP) emulate the scalar responses $P_0$, $\eta_0$, $W_0$, $T_{f,\rm pk}$, $T_{w,\rm pk}$ and $T_{\rm ci}$. The transient emulator is validated on 26 held-out runs and the scalar emulators by eight-fold cross-validation, and all emulators are then refitted to the 128 runs for the optimization. The predictive variance of the Gaussian processes is not used, because it covers neither the truncation of the principal-component basis nor the extraction of peaks; the surrogate error is represented by the validation error of each response instead. With these emulators the $10^7$ evaluations of a nested reliability analysis take minutes \rev{on a desktop workstation with a 16-core AMD Ryzen~9 9950X processor}.

Fixing one set of temperature limits in the search would require a new optimization whenever a licensing or material limit changes. The second step therefore keeps the temperature limits out of the search (Fig.~\ref{fig:workflow}). For every candidate operating point $\dd$ proposed by the outer optimizer, an inner sample-average approximation (SAA) loop propagates the full uncertainty vector $\mathbf z=(\xib,\mathbf e,\bm\varepsilon)$ using common random numbers (\ref{app:settings}) to compute $\E_{\mathbf z}[\eta_0]$ and all response quantiles.

The outer NSGA-II optimizer \cite{deb2002} treats the 95th percentiles of the coolant-outlet and fuel peaks as objectives next to the mean net shaft efficiency, and enforces the fixed pressure, rated-power and pseudo-critical operability constraints:
\begin{equation}
\begin{gathered}
\max_{\dd}\ \E_{\mathbf z}[\eta_0],\quad \min_{\dd}\ Q_{0.95}[T_{\rm pk}],\quad \min_{\dd}\ Q_{0.95}[T_{f,\rm pk}]\\
\text{s.t.}\quad Q_{0.95}[p_{\rm pk}]\le p_{\rm lim},\quad Q_{0.95}[P_0]\le P_{\rm rated},\quad Q_{0.05}[\Delta T_{\rm pc}]\ge10\,\mathrm K .
\end{gathered}
\label{eq:robust}
\end{equation}
The two temperature quantiles are objectives because each operating lever moves them in opposite directions (Section~\ref{sec:operating_maps}). $Q_{0.95}[T_{w,\rm pk}]$ is evaluated and stored for every candidate, so that cladding limits can be applied in the screening without a new search (Section~\ref{sec:voi_method}). Mean net shaft efficiency $\E_{\mathbf z}[\eta_0]$ is chosen as the primary performance objective because it provides a dimensionless thermodynamic and fuel-utilization metric that scales directly with net shaft output whenever the rated-power constraint $Q_{0.95}[P_0]\le P_{\rm rated}$ is active (as at the outlet-governed optimum A). Where looser outlet limits or additional fuel-side constraints allow the optimal initial power $P_0$ to drop below $P_{\rm rated}$, maximizing $\E_{\mathbf z}[\eta_0]$ and maximizing net shaft power $\E_{\mathbf z}[W_0]$ diverge, so Section~\ref{sec:results} reports both metrics alongside each other.

NSGA-II operates in unit-cube coordinates with the same reciprocal-flow scaling as the training design. It uses binary tournament selection, simulated binary crossover (distribution index 15, probability 0.9), polynomial mutation (index 20, probability $1/3$ per variable), elitist survival of the best of parents and offspring, and Deb's constrained-domination ranking. The main three-objective search runs a population of 200 for 150 generations (30\,200 candidates, or about $3.9\times10^6$ surrogate evaluations per seed). Two-objective searches with the mean efficiency and the outlet quantile as objectives, used for the deterministic comparison and the ablations, run 100 candidates for 100 generations from three to five seeds (Table~\ref{tab:settings}). All designs evaluated by the three- and two-objective full-uncertainty searches (120\,900 designs) are kept in the archive, and not only the Pareto front, so that a cladding or joint limit can select a design that is not on the three-objective front.

\subsection{The archive of evaluated designs yields governing limits, measurement values and residual risk}\label{sec:voi_method}\label{sec:ver_method}
The archive supports three analyses: which limits govern and what each kelvin of a limit is worth, what each measurement before commissioning is worth, and which plants carry the residual risk.

The first analysis maps the governing limits. For any temperature-limit vector $\mathbf L=(L_{\rm out},L_{\rm fuel},L_{\rm clad})$, screening the archive against Eq.~(\ref{eq:req}) and the operability bound returns the most efficient admissible operating point and its efficiency, an estimate $\widehat{\eta}^*(\mathbf L)$ of the optimum of Eq.~(\ref{eq:general}). Sweeping $\mathbf L$ over requirement space without a new search shows how the optimal settings change with the limits. The robust optima A and B of Section~\ref{sec:results} are obtained in this way.

The cost of each requirement is its \emph{shadow price} $\lambda_k=\partial\eta^*/\partial L_k$, the efficiency gained per kelvin of relaxation, computed by central differences in $L_k$ \rev{on the archive optimum, with steps of $\pm1$~K for the outlet, $\pm4$~K for the fuel and $\pm2$~K for the cladding requirement}. A requirement with $\lambda_k>0.004$~pt/K is classified as governing\rev{; a smaller price changes the best efficiency across the difference step by less than 0.01--0.03 points, which is within the 0.02--0.04-point spread of the selected optima between independent searches (\ref{app:extra})}. Mapping the governing requirements over $(L_{\rm out},L_{\rm fuel},L_{\rm clad})$ gives the governing-limit map, which shows which limit restricts the efficiency and what relaxing or qualifying it is worth.

The second analysis evaluates whether measuring a physical parameter before commissioning improves the operating decision under each governing limit. Classical value-of-information theory \cite{raiffa1961,strong2014} defines the expected value of partial perfect information (EVPPI) for expected-utility problems, where the value of information cannot be negative. Here the operator must meet the reliability requirements for the plant at hand. Once a plant-specific parameter $\theta$ is measured, a high risk for an unfavourable outcome cannot be offset by excess margin for favourable ones, so the $\alpha$-level requirements must hold \emph{conditionally} on each outcome.

We evaluate this measure-then-operate policy for $f_h$, $f_f$, $f_c$, and the uncertain part $0.457f_f+0.49f_c$ of the isothermal temperature coefficient $\alpha_{\rm iso}$ that a start-up physics test would measure. For each outcome $\theta$, the post-measurement problem re-optimizes the operating point subject to the conditional reliability bounds of Eq.~(\ref{eq:req}) and the operability margin over the remaining unmeasured uncertainties $\mathbf z\mid\theta$:
\begin{equation}
\begin{aligned}
V(\mathbf L\mid\theta) &= \max_{\dd\in\mathcal D}\ \E_{\mathbf z\mid\theta}[\eta_0]\quad\text{subject to the conditional requirements},\\
\mathrm{EVPPI}^{\rev{\rm c}}_\theta(\mathbf L) &= \E_\theta\!\Big[\big(V(\mathbf L\mid\theta)-\eta^*(\mathbf L)\big)\,\mathbf 1_{\rm adm}(\theta)\Big],
\end{aligned}
\end{equation}
where $\mathbf 1_{\rm adm}(\theta)=1$ when an admissible operating point exists within $\mathcal D$ for outcome $\theta$ and $0$ otherwise. 

The measurement thus has two separate results, and no monetary penalty has to be assigned to a violation. The first is the efficiency gain $\mathrm{EVPPI}^{\rev{\rm c}}_\theta(\mathbf L)$, averaged over the prior with outcomes without an admissible point counted at zero. The second is the fraction of such outcomes, $p_{\rm inf}(\theta;\mathbf L)=\Pr_\theta(\mathbf 1_{\rm adm}(\theta)=0)$, which identifies plants that cannot meet the requirements at any operating point in $\mathcal D$ and need derating or a design change; the efficiency that derating would cost is not included in the EVPPI. Note that counting infeasible strata at zero introduces a step change when a marginal unfavourable stratum transitions from feasible (where conditional compliance yields a negative gain $V(\mathbf L\mid\theta)-\eta^*(\mathbf L)<0$) to infeasible (counted at zero and tracked separately via $p_{\rm inf}$); accordingly, $\mathrm{EVPPI}^{\rev{\rm c}}_\theta(\mathbf L)$ should always be read together with $p_{\rm inf}(\theta;\mathbf L)$ whenever $p_{\rm inf}>0$. When every outcome admits an operating point, each outcome meets the requirements at level $\alpha$, so the overall exceedance probability does not increase and the gain is not obtained by accepting more risk. Because conditional compliance is stricter than compliance on average for unfavourable outcomes, $\mathrm{EVPPI}^{\rev{\rm c}}_\theta(\mathbf L)$ can be slightly negative where a requirement is just becoming active. The quantity is therefore a conditional-reliability variant of the EVPPI\rev{, and we mark it with a superscript c (conditional compliance) to distinguish it from the classical definition; EVPPI in the text refers to this variant}: it measures the efficiency that a measurement releases under a compliance policy, it is not an expected-utility value, and, unlike the classical EVPPI, it is not guaranteed to be non-negative, so that the joint value serves as a reference and not as a strict upper bound.

For each scalar measurement, we discretize the prior into ten equal-probability outcome strata, each propagated with 64 conditional draws of the remaining uncertainties using common random numbers across outcomes; the pre-measurement baseline uses the pooled 640 draws, so that both terms share one sample and most of the sampling error cancels in the difference. Because these ten strata are deterministic equal-probability quantiles of the prior rather than independent identically distributed (i.i.d.) random draws, the spread of $V(\mathbf L\mid\theta)-\eta^*(\mathbf L)$ across strata reflects the dispersion of the post-measurement decision across possible measurement outcomes (positive gains for favourable realizations, losses or infeasibility for unfavourable ones) rather than Monte Carlo sampling error of the stratified mean. \rev{For $f_h$, $f_f$ and $f_c$ each stratum fixes $\theta$ at the midpoint quantile of its decile, which for the uniform prior is the conditional median of the stratum; for $\alpha_{\rm iso}$ each stratum draws its 64 $(f_f,f_c)$ pairs from within the decile.} Joint perfect information about $\xib$ is evaluated across 16 Sobol outcomes. Both the baseline and conditional problems are solved with a constrained single-objective evolutionary search started from the archive, followed by COBYLA local refinement from the three leading candidates (populations of 32--36 over 36--40 generations, two seeds for the baseline; Table~\ref{tab:settings}). The value of each measurement is followed along two paths, tightening $L_{\rm fuel}$ at $L_{\rm out}=650~^\circ$C and tightening $L_{\rm clad}$ with the fuel limit free, and the analysis is repeated for three alternative priors, two of different shape and one of half the width (Section~\ref{sec:voi}).

The third analysis addresses residual risk and variance-based sensitivity. To see whether a common operating point for the fleet hides a concentration of risk, we hold the pre-measurement operating point fixed and resolve its conditional exceedance probability across each outcome stratum of $\theta$. Variance-based indices are the conventional basis for ranking uncertainties and serve as the reference for the value of information. We compute first-order and total-effect Sobol indices \cite{sobol2001} using the Saltelli and Jansen estimators \cite{saltelli2010,jansen1999} ($N=4096$ base samples from a 12-dimensional scrambled Sobol sequence) globally across $(\dd,\xib)$, pointwise along emulated transient histories, and conditionally over $\xib$ at fixed operating points.

Four checks support the results. First, the transient emulator is tested on 26 held-out Flownex SE transients and the scalar emulators by eight-fold cross-validation (Table~\ref{tab:val}). Second, optimizer convergence is monitored by the archive hypervolume \cite{zitzler1999} and by repeating each search from several seeds (\ref{sec:conv}). Third, the quantiles of the selected designs are re-evaluated with 4096 uncertainty samples, and the scatter of the 128-sample quantile is measured over 200 independent sample sets. Fourth, fifteen additional Flownex SE simulations, not used for training, are run at the deterministic and robust optima (Section~\ref{sec:detrob}, Table~\ref{tab:ver}). They check the emulators at the realizations on which the selected designs depend, whereas the exceedance probabilities themselves are computed with the emulators.

\section{Results and discussion}\label{sec:results}\label{sec:discussion}

In this section we evaluate the framework on the S-CO$_2$ MMR. The objective is to establish the accuracy of the emulators and the way each lever trades outlet margin against fuel margin, to quantify what deterministic optimization costs in exceedance probability and what robustness costs in efficiency and annual energy, to identify which limit governs and what each kelvin of it is worth, and to determine which measurement is worth making first and which plants carry the residual risk.

\subsection{The emulators reproduce the feedback-driven transients, and every lever trades outlet margin against fuel margin}\label{sec:results_validation}\label{sec:operating_maps}
\begin{figure}[t!]\centering
\includegraphics[width=\linewidth]{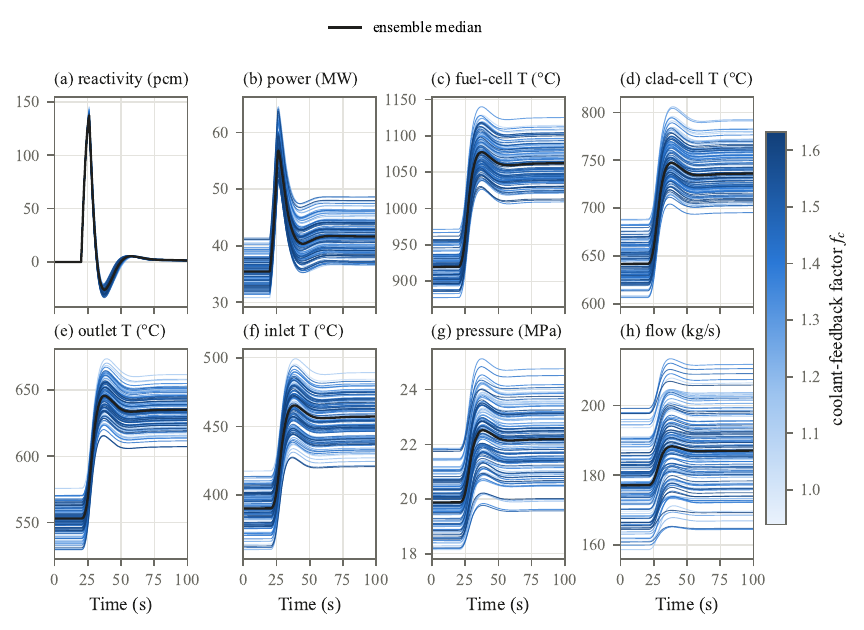}
\caption{Transient responses of the 128 training runs coloured by the coolant-coefficient multiplier $f_c$, with the ensemble median. The 213~pcm reactivity ramp is inserted between 20 and 26~s.}\label{fig:trans}
\end{figure}

The 128 joint Flownex simulations cover the excursion across operating levers and epistemic parameters (see Fig.~\ref{fig:trans}). The fission power peaks at 26.0--26.5~s, at the end of the 20--26~s reactivity ramp, and the core-outlet coolant temperature peaks later, at 37--39~s; every maximum occurs inside the 100~s window. Across the training design the temperature peaks span 615--674\,$^\circ$C at the core outlet, 1026--1140~$^\circ$C for the cell-averaged fuel and 704--806~$^\circ$C for the cell-averaged cladding. The peaks are therefore taken from complete time histories and not from steady-state quantities.

\begin{figure}[t!]\centering
\includegraphics[width=\linewidth]{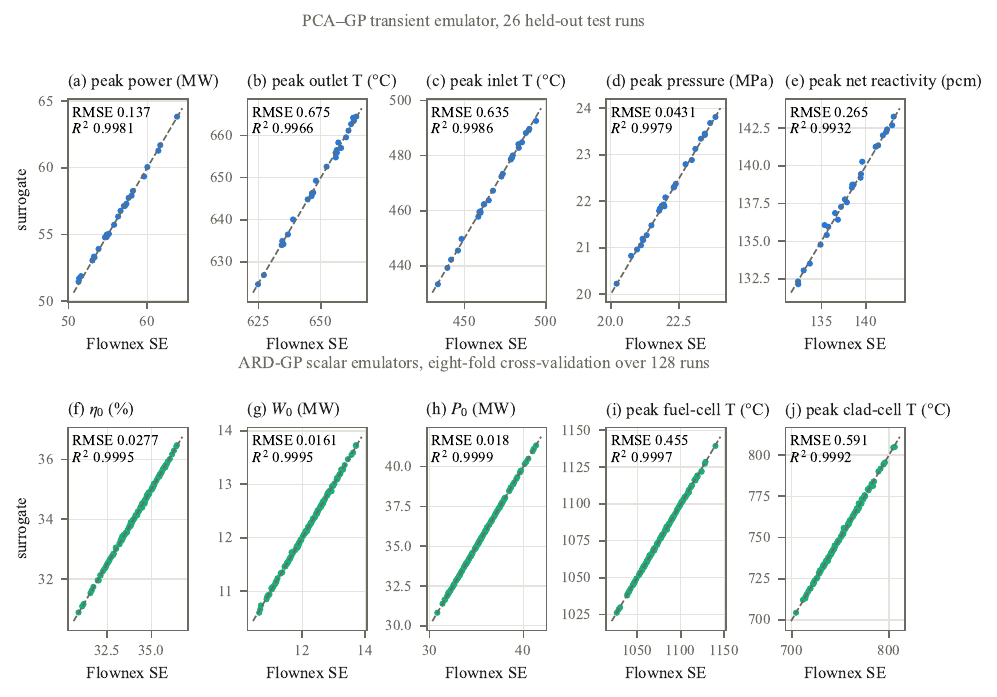}
\caption{Surrogate prediction accuracy. (a--e) Peak responses reconstructed by PCA--GPR for the held-out Flownex SE runs. (f--j) Scalar GPR predictions from eight-fold cross-validation.}\label{fig:val}
\end{figure}

Both surrogate layers are accurate over the six-dimensional domain (Fig.~\ref{fig:val}, Table~\ref{tab:val}). On 26 held-out Flownex SE transients the 12-component PCA--GPR emulator reconstructs the six time histories with normalized RMSEs of 0.1--0.7\%, and the peak RMSEs are 0.675~$^\circ$C for the core-outlet temperature and 0.043~MPa for the compressor-discharge pressure ($R^2 \ge 0.993$ for all extracted peaks). In eight-fold cross-validation the scalar ARD-GP emulators reach RMSEs of 0.028 percentage points for the net shaft efficiency and 0.46 and 0.59~$^\circ$C for the fuel and cladding peaks ($R^2 \ge 0.999$). These validation errors are propagated as surrogate error in the robust optimization, and Section~\ref{sec:ver} compares the surrogates with Flownex SE runs at the selected optima.

\begin{figure}[t!]\centering
\includegraphics[width=\linewidth]{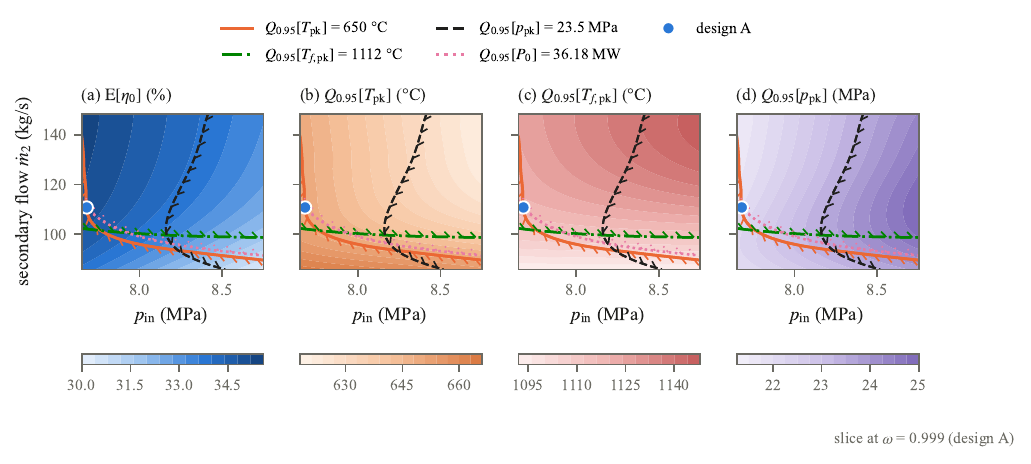}
\caption{Robust response contours (full uncertainty) across compressor-inlet pressure and secondary-loop flow at a near-nominal shaft speed ($\omega=0.999$, matching the outlet-governed optimum in Section~\ref{sec:detrob}): (a) mean net shaft efficiency, (b) 95th-percentile outlet peak, (c) 95th-percentile fuel peak, and (d) 95th-percentile pressure peak, with active requirement contours.}\label{fig:maps}
\end{figure}

In a direct-cycle S-CO$_2$ microreactor the levers that raise the conversion efficiency also change the accident peaks. Figure~\ref{fig:maps} shows the robust statistics over the $(p_{\rm in},\dot m_2)$ plane at $\omega=0.999$, the speed of the outlet-governed optimum A of Section~\ref{sec:detrob}, and Table~\ref{tab:levers} gives the effect of each of the three levers at A. The mean net shaft efficiency rises towards lower compressor-inlet pressure and higher secondary-loop flow. Within the plane, the high-efficiency region is bounded by the outlet-temperature limit at low inlet pressure and by the rated initial thermal power at high flow.

\begin{table}[t!]\centering\small
\caption{Effect of each lever at the robust optimum A: change of the robust statistics for a step of one lever (central differences over 4096 samples of the full uncertainty).}\label{tab:levers}
\fitbox{\begin{tabular}{lrrrrr}\toprule
Lever step & $\E[\eta_0]$ (points) & $Q_{0.95}[P_0]$ (MW) & $Q_{0.95}[T_{\rm pk}]$ (K) & $Q_{0.95}[T_{f,\rm pk}]$ (K) & $Q_{0.95}[T_{w,\rm pk}]$ (K)\\\midrule
$\omega$: $+0.01$ & $-0.25$ & $+0.54$ & $-3.3$ & $+2.7$ & $-2.3$\\
$\dot m_2$: $+10$\,kg/s & $+0.20$ & $+0.50$ & $-0.5$ & $+5.0$ & $+1.1$\\
$p_{\rm in}$: $+0.1$\,MPa & $-0.22$ & $+0.39$ & $-2.5$ & $+1.2$ & $-2.2$\\
\bottomrule\end{tabular}}\end{table}

Each lever moves the outlet and fuel peaks in opposite directions. Raising the secondary flow or the inlet pressure lowers the 95th-percentile core-outlet peak temperature over 97\% and 100\% of the mapped plane, and raises the 95th-percentile fuel peak temperature over 95\% and 96\% of it; the speed acts in the same way (Table~\ref{tab:levers}). The reason is the initial state. A higher speed, a stronger heat sink and a higher inventory pressure all lower the coolant temperatures in the core, which raises the critical initial power $P_0$ and with it the fuel-to-coolant temperature difference to which the excursion is added. The outlet temperature follows the coolant and the fuel temperature follows the power. The cladding peak temperature follows the outlet peak temperature for the speed and the inlet pressure, and the fuel peak temperature for the secondary flow. No lever therefore lowers the coolant-side and the fuel-side peak temperatures together, which is why both $Q_{0.95}[T_{\rm pk}]$ and $Q_{0.95}[T_{f,\rm pk}]$ are objectives in Eq.~(\ref{eq:robust}). Efficiency is gained by lowering the speed and the inlet pressure, which raises the outlet peak temperature, and by raising the secondary flow, which raises the fuel peak temperature and the initial power.

Across the training design (Fig.~\ref{fig:cycle} in \ref{app:extra}), the net shaft efficiency spans 30.9--36.4\% and the critical initial power 30.8--41.3~MW. Increasing the shaft speed raises the turbine output by 36.1~MW and the compressor work by 26.5~MW per unit normalized speed, so the net shaft power rises by 9.7~MW per unit speed, or 0.8\% per percent of speed. The critical power rises by 52~MW per unit speed, or 1.5\% per percent, so the efficiency falls by 0.23 points per percent of speed. The efficiency correlates negatively with the compressor-inlet temperature ($r=-0.90$ across 49--79~$^\circ$C). The 5th-percentile pseudo-critical margin is at least 16.8~K everywhere in the decision domain, above the 10\,K operability bound, so the efficiency gains reported below do not come from operating close to the pseudo-critical line.

\FloatBarrier

\subsection{A deterministic optimum exceeds its limit in 48\% of realizations, while the robust optimum keeps a 1.19-point gain over the reference}\label{sec:detrob}\label{sec:sel}\label{sec:ver}
The deterministic optimum at nominal inputs is compared with the robust optimum A selected under the same 650~$^\circ$C outlet-temperature limit, and both with the fixed KAIST reference setting ($\omega=1.000$, $\dot m_2=100.0~\mathrm{kg/s}$, $p_{\rm in}=8.00~\mathrm{MPa}$). Table~\ref{tab:sel} also lists point B, obtained when a fuel-temperature limit at the level of the reference point ($1112.4~^\circ$C) is imposed together with the outlet limit (Section~\ref{sec:regimes}). All four designs are evaluated on the same 4096-sample uncertainty set.

\begin{figure}[t!]\centering
\includegraphics[width=\linewidth]{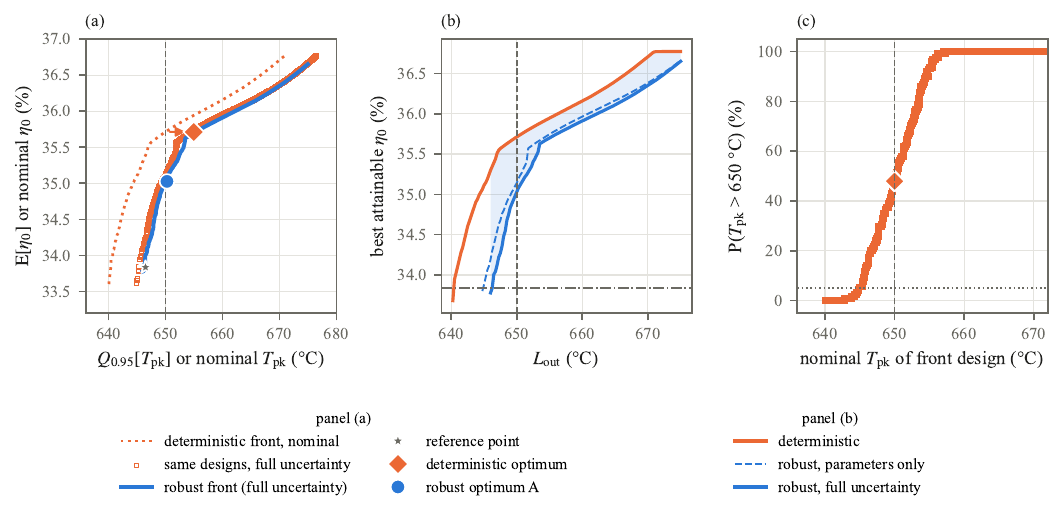}
\caption{Deterministic versus robust selection for the outlet-temperature requirement. (a) Robust objective space: deterministic front with nominal peaks (dotted), the same designs under full uncertainty (squares), robust front (line); the arrow shows how the deterministic optimum moves when uncertainty is propagated. (b) Best attainable efficiency against the requirement for the deterministic and robust formulations; the shaded gap is the price of robustness. (c) Probability that the outlet peak exceeds 650~$^\circ$C along the deterministic front.}\label{fig:detrob}
\end{figure}

\begin{figure}[t!]\centering
\includegraphics[width=\linewidth]{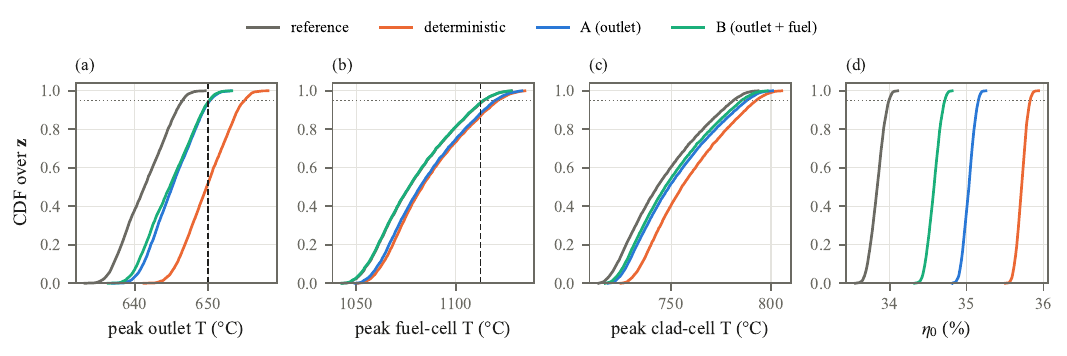}
\caption{Cumulative distributions over the full uncertainty at the selected operating points: (a) outlet peak temperature, (b) fuel peak temperature, (c) cladding peak temperature, (d) efficiency. Dashed: requirements; dotted: 95th percentile.}\label{fig:cdf}
\end{figure}

Figure~\ref{fig:detrob} separates two effects: propagating uncertainty through a design chosen deterministically, and including the uncertainty in the search. Along the whole deterministic Pareto front in panel (a), propagating the full uncertainty raises the 95th-percentile outlet peak temperature by 4.2--6.0~$^\circ$C (squares), which moves the deterministic optimum beyond the limit. Panel (c) shows the size of this exposure: deterministic designs whose nominal peaks lie between 646 and 650~$^\circ$C exceed the limit with a mean probability of 35\% once uncertainty is included. The search with embedded UQ gives the robust Pareto front (solid line), and its efficiency gap to the deterministic front (panel b) is the price of robustness for any outlet limit.

The cumulative distributions in Fig.~\ref{fig:cdf} agree with the first property of Section~\ref{sec:general}. The deterministic optimum lies on the limit ($650.0~^\circ$C nominally) and its outlet peak has a standard deviation of about $3~^\circ$C, so the distribution is centred on the limit and the exceedance probability is 48.0\% in the 4096-sample re-evaluation. This optimum lies on the lower edge of the inlet-pressure range, so its statistics under control error use the surrogates up to 0.05~MPa outside the training range; with parameter uncertainty alone the exceedance probability is 47.7\%. The robust optimum A exceeds the limit in 6.3\% of realizations at a mean efficiency of 35.03\%. It gives up 0.68 efficiency points relative to the deterministic optimum (35.71\%) and gains 1.19 points and 0.35~MW of mean net shaft power over the reference point (33.84\%). At A, $Q_{0.95}[P_0]=36.17$~MW is within the 36.18~MW rated-power limit, whereas the reference setting reaches 36.37~MW under control tolerances and is therefore not an admissible design of the robust problem.

\rev{A conservative (bounding) analysis would combine unfavourable input values deliberately instead of using nominal ones. We therefore also solved the deterministic problem with every requirement checked at its own worst combination of the inputs: the physical parameters at the end points of their ranges ($2^3$ corners), the control errors at their tolerances ($2^3$ corners) and the emulator error at $+2\sigma$ of each response, with the best-estimate efficiency as the objective (NSGA-II, five seeds, same inset decision box). Under these bounding inputs no operating point in the decision box meets the 650~$^\circ$C outlet limit: every design whose bounding outlet peak is at or below 650~$^\circ$C has a bounding initial power of at least 36.59~MW, above the 36.18~MW rating. With the control devices fixed (Section~\ref{sec:model}), lower coolant temperatures weaken the negative feedback and raise the initial power, so the outlet and rated-power requirements cannot both be met at their individual worst cases. The lowest bounding outlet peak compatible with the rating is 652.4~$^\circ$C; relaxed to 653~$^\circ$C, the bounding optimum reaches 34.22\%, 0.81 points below A. Placing each input at its one-sided 95\% value instead (the 5th or 95th percentile of each prior, 90\% of each control tolerance and $+1.645\sigma$) gives the same picture: the lowest admissible bounding outlet peak is 651.0~$^\circ$C, and at 652~$^\circ$C the bounding optimum reaches 34.34\%. With the fuel requirement of B added, the bounding fuel peak stays above 1126~$^\circ$C for every design whose bounding outlet peak is at or below 655~$^\circ$C, so B has no bounding counterpart either. The robust optimum A therefore lies between the two deterministic practices: it is far safer than the nominal optimum (6.3 instead of 48.0\% exceedance), and it provides an admissible operating point at the 650~$^\circ$C limit, which the bounding approach does not, with 0.7--0.8 points more efficiency than the bounding approach obtains even at a relaxed limit.}

\begin{table}[t!]\centering\small
\caption{Selected operating points. The response statistics use 4096 samples of parameter, control and emulator uncertainty; because of nonlinearity under uncertainty propagation, the stochastic mean at the reference point (33.84\%, 12.24~MW) is slightly below its nominal steady state in Table~\ref{tab:steady} (33.89\%, 12.26~MW). The fuel threshold of B, 1112.4~$^\circ$C, is the 95th-percentile fuel peak of the reference point in the 128-sample inner loop; with 4096 samples the fuel and cladding quantiles of the reference point, A and B are 1.2--1.5~$^\circ$C higher (consistent with their roughly seven-fold larger spread relative to $T_{\rm pk}$). The last row evaluates violations of $T_{\rm pk}>650~^\circ$C or $T_{f,\rm pk}>1112.4~^\circ$C. The annual shaft-energy comparison uses a common 8,322 equivalent full-load hours per year.}\label{tab:sel}
\fitbox{\begin{tabular}{lrrrr}\toprule
 & Reference & Deterministic & Robust A & Robust B\\
 & & & (outlet) & (outlet + fuel)\\\midrule
Speed $\omega$ & 1.000 & 0.988 & 0.999 & 0.988\\
Secondary flow $\dot m_2$ (kg/s) & 100.0 & 148.8 & 110.8 & 103.0\\
Inlet pressure $p_{\rm in}$ (MPa) & 8.00 & 7.60 & 7.68 & 7.89\\\midrule
Mean efficiency $\E[\eta_0]$ (\%) & 33.84 & 35.71 & 35.03 & 34.57\\
Mean net shaft power (MW) & 12.24 & 12.74 & 12.59 & 12.31\\
Annual shaft-energy gain (GWh/yr) & 0.00 & $+4.16$ & $+2.91$ & $+0.58$\\
$Q_{0.95}[P_0]$ (MW) & 36.37 & 35.95 & 36.17 & 35.80\\
$Q_{0.95}[T_{\rm pk}]$ ($^\circ$C) & 646.5 & 655.0 & 650.2 & 650.2\\
$Q_{0.95}[T_{f,\rm pk}]$ ($^\circ$C) & 1113.9 & 1121.1 & 1119.7 & 1113.8\\
$Q_{0.95}[T_{w,\rm pk}]$ ($^\circ$C) & 781.1 & 792.4 & 787.7 & 785.2\\
$Q_{0.95}[p_{\rm pk}]$ (MPa) & 23.12 & 21.13 & 22.03 & 22.54\\
$Q_{0.05}[\Delta T_{\rm pc}]$ (K) & 24.8 & 17.6 & 20.5 & 22.1\\
P($T_{\rm pk}>650\,^\circ$C) (\%) & 0.0 & 48.0 & 6.3 & 5.8\\
\rev{P($T_{f,\rm pk}>1112.4\,^\circ$C) (\%)} & \rev{6.4} & \rev{13.2} & \rev{11.5} & \rev{6.2}\\
P(any outlet or fuel violation) (\%) & 6.4 & 54.5 & 17.0 & 11.4\\
\bottomrule\end{tabular}}\end{table}

The exceedance probabilities of the deterministic optimum and of A refer to the outlet limit alone, which is the requirement imposed in the search. The last row of Table~\ref{tab:sel} gives the probability of exceeding either the outlet or the fuel limit: 17.0\% at A, against 54.5\% at the deterministic optimum and 6.4\% at the reference setting, whose 95th-percentile outlet peak keeps a margin of 3.5~$^\circ$C. Robustness to the outlet limit therefore does not imply robustness to every limit, and the 1.19-point gain over the reference setting is bought partly with a smaller fuel margin; optimum B lowers the joint probability to 11.4\% by adding the fuel requirement. Holding a joint exceedance probability of 5\% would require the individual levels to be set below 5\%, for example by a Bonferroni split over the requirements, at a further cost in efficiency that is not quantified here.

Table~\ref{tab:ablation} separates the price of robustness by source of uncertainty. Of the 0.68 points given up relative to the deterministic optimum at 650~$^{\circ}$C, the physical parameters account for 0.57 points (84\%) and control tolerances and surrogate error together for 0.11 points (16\%), so most of the price can in principle be recovered by measuring physical parameters. \rev{The deterministic optimum lies at the lower inlet-pressure bound of the full decision box (7.60~MPa), which the robust search, confined to the box inset by the control tolerances, cannot reach. Repeating the deterministic search on the inset box (five seeds) gives 35.68\%, so the difference in domain accounts for only 0.03 of the 0.68 points.} Tightening the outlet requirement to 646--648~$^{\circ}$C raises the cost of parameter uncertainty to 0.8--1.1 points \rev{(Fig.~\ref{fig:detrob}b)}, and relaxing it to 652--660~$^{\circ}$C lowers it to about 0.2 points. At 650~$^{\circ}$C, raising the reliability from 95\% to 99\% costs a further 0.08 points, and lowering it to 90\% recovers 0.12 points. These small costs (from the parameters-only searches of Table~\ref{tab:settings}) reflect the bounded uniform priors: with $f_c$ dominating the outlet-peak spread, $Q_{0.99}$ exceeds $Q_{0.95}$ by only about 4\% of the response range. Priors with unbounded tails would make high reliability considerably more expensive.

Repeated seeds and the larger uncertainty sample confirm the numerical accuracy (\ref{sec:conv}). Independent NSGA-II seeds reproduce the outlet-governed optimum to within 0.02 efficiency points. In the 4096-sample re-evaluation, point A has $Q_{0.95}[T_{\rm pk}]=650.25~^\circ$C, $0.25~^\circ$C above the limit. This is the optimistic bias of a sample-average approximation \cite{kleywegt2002} and \rev{is comparable to} the $0.25~^\circ$C standard deviation over 200 independent 128-sample sets. A search buffer of 0.3~K, which would bring the out-of-sample exceedance to 5.0\%, costs about 0.05 efficiency points at the local shadow price, which is small against the 1.19-point gain. The criterion used here is a point estimate of the 95th percentile; in BEPU terms it is a 95/50 rather than a 95/95 statement. With 4096 emulator samples the sampling-confidence margin on $Q_{0.95}[T_{\mathrm{pk}}]$ is about \rev{0.16}~K \rev{at A (the one-sided 95/95 bound is the 182nd-largest of the 4096 values)}, small compared with the emulator error propagated through $\varepsilon$, so a 95/95 version of the requirement would move optimum A only marginally\rev{, by about 0.03 efficiency points at the shadow price of 0.18 points per kelvin}.

\begin{table}[t!]\centering\small
\caption{Contribution of each source of uncertainty to the robust optimum at $L_{\rm out}=650~^\circ$C (two-objective problem; each partial-uncertainty optimum is re-evaluated with 4096 samples of the full uncertainty, so finite-sample SAA scatter produces minor non-monotonicity in the re-evaluated exceedance).}\label{tab:ablation}
\fitbox{\begin{tabular}{lrrrrrr}\toprule
Uncertainty in the inner loop & $\omega$ & $\dot m_2$ (kg/s) & $p_{\rm in}$ (MPa) & $\E[\eta_0]$ (\%) & $Q_{0.95}[T_{\rm pk}]$ ($^\circ$C) & P($T_{\rm pk}>650$) (\%)\\\midrule
parameters only & 0.998 & 116.9 & 7.68 & 35.14 & 650.32 & 6.7\\
parameters + control error & 0.997 & 112.5 & 7.68 & 35.10 & 650.67 & 8.6\\
parameters + emulator error & 0.996 & 114.3 & 7.72 & 35.06 & 649.83 & 4.4\\
full (parameters, control, emulator) & 0.999 & 110.8 & 7.68 & 35.03 & 650.25 & 6.3\\
\bottomrule\end{tabular}}\end{table}

\begin{figure}[t!]\centering
\includegraphics[width=\linewidth]{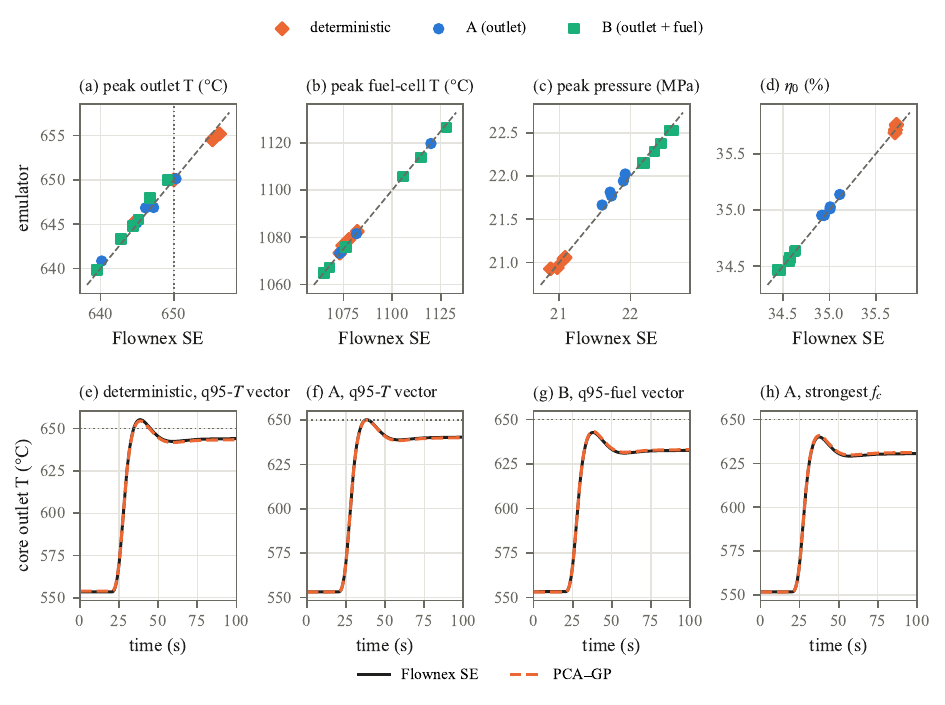}
\caption{Independent surrogate verification at the selected operating points: (a--d) Flownex SE versus emulator for the outlet peak temperature, fuel peak temperature, pressure peak and efficiency at the deterministic optimum and optima A and B; (e--h) outlet-temperature transients for four verification runs.}\label{fig:ver}
\end{figure}

All operating and measurement conclusions depend on the surrogates near the 95th-percentile limits. Fifteen additional Flownex SE simulations, not used for training, were therefore run at the deterministic optimum (four runs, omitting the fuel-tail vector because no fuel limit was imposed there) and at the robust optima A (five runs) and B (six runs, including both the rerun and next-nearest pressure-tail case): at the nominal inputs, at the realizations nearest the 95th percentiles of the outlet, fuel and pressure peaks, and at the strongest coolant coefficient (Fig.~\ref{fig:ver}, Table~\ref{tab:ver}). At the \rev{outlet- and pressure-percentile} realizations of the deterministic optimum, Flownex SE gives outlet peaks of 655.31--656.26~$^\circ$C, 5--6~$^\circ$C above the limit. At the outlet-percentile realization of A it gives 650.31~$^\circ$C (emulator 650.14~$^\circ$C), and at the fuel-percentile realization of B 1114.9~$^\circ$C (emulator 1113.9~$^\circ$C). Over the 15 runs the largest differences are 1.23~$^\circ$C in outlet temperature, 1.76~$^\circ$C in fuel temperature, 0.10~MPa in pressure and 0.037 efficiency points. At the outlet-tail realizations the emulator under-predicts the Flownex SE peak in three of four cases (by 0.17~$^{\circ}$C at A and by 0.78 and 1.06~$^{\circ}$C at the deterministic optimum), i.e.\ it is slightly non-conservative in the tail, by at most 1.6 times the RMSE propagated through $\varepsilon$.

An initial steady-state solution failed at the first attempt for the pressure-percentile input of B, so Table~\ref{tab:ver} reports both the converged rerun and the next-nearest realization. Designs optimized on a surrogate are known to violate constraints when re-run in the full model \cite{seurin2026}; here the full model reproduces the surrogate at the selected realizations. The exceedance probabilities themselves are computed with the surrogate.

\begin{table}[t!]\centering\small
\caption{Independent Flownex SE verification runs (not used in training): Flownex SE (FX) versus emulator (EM). q95-$T$/q95-$p$/q95-$f$: realization nearest the 95th percentile of the outlet, pressure, or fuel peak (including sampled control error); $\dagger$: next-nearest pressure-tail realization included alongside the rerun following an initial steady-state solver failure.}\label{tab:ver}
\fitbox{\begin{tabular}{llrrrrrrrr}\toprule
Design & Vector & \multicolumn{2}{c}{$T_{\rm pk}$ ($^\circ$C)} & \multicolumn{2}{c}{$T_{f,\rm pk}$ ($^\circ$C)} & \multicolumn{2}{c}{$p_{\rm pk}$ (MPa)} & \multicolumn{2}{c}{$\eta_0$ (\%)}\\
& & FX & EM & FX & EM & FX & EM & FX & EM\\\midrule
Deterministic & nominal & 650.02 & 650.00 & 1082.1 & 1082.5 & 20.97 & 20.94 & 35.712 & 35.714\\
Deterministic & q95-$T$ & 655.31 & 654.53 & 1077.8 & 1079.0 & 21.07 & 21.04 & 35.721 & 35.752\\
Deterministic & q95-$p$ & 656.26 & 655.20 & 1074.7 & 1076.4 & 21.08 & 21.06 & 35.724 & 35.761\\
Deterministic & max $f_c$ & 644.76 & 645.32 & 1073.1 & 1073.3 & 20.88 & 20.93 & 35.707 & 35.687\\
Robust A & nominal & 644.96 & 645.15 & 1081.7 & 1081.5 & 21.73 & 21.77 & 35.009 & 35.028\\
Robust A & q95-$T$ & 650.31 & 650.14 & 1073.9 & 1073.9 & 21.71 & 21.81 & 35.112 & 35.138\\
Robust A & q95-$p$ & 647.26 & 646.89 & 1065.1 & 1064.9 & 21.93 & 22.02 & 34.944 & 34.952\\
Robust A & q95-$f$ & 646.16 & 646.85 & 1119.9 & 1119.8 & 21.90 & 21.94 & 34.917 & 34.953\\
Robust A & max $f_c$ & 640.16 & 640.85 & 1073.1 & 1073.3 & 21.60 & 21.66 & 35.008 & 35.011\\
Robust B & nominal & 644.45 & 644.79 & 1076.4 & 1075.9 & 22.33 & 22.29 & 34.577 & 34.575\\
Robust B & q95-$T$ & 649.14 & 649.98 & 1105.7 & 1105.8 & 22.43 & 22.38 & 34.624 & 34.631\\
Robust B & q95-$p$ & 645.17 & 645.52 & 1065.0 & 1064.9 & 22.54 & 22.53 & 34.475 & 34.465\\
Robust B & q95-$p$$^\dagger$ & 646.75 & 647.98 & 1127.9 & 1126.7 & 22.60 & 22.53 & 34.440 & 34.466\\
Robust B & q95-$f$ & 642.80 & 643.36 & 1114.9 & 1113.9 & 22.19 & 22.15 & 34.637 & 34.638\\
Robust B & max $f_c$ & 639.50 & 639.83 & 1067.7 & 1067.2 & 22.18 & 22.15 & 34.566 & 34.545\\
\bottomrule\end{tabular}}\end{table}

Expressed as annual energy at a 95\% capacity factor (8,322 equivalent full-load hours per year), moving from the reference setting (12.24~MW) to the robust optimum A (12.59~MW) gives an additional 2.91~GWh/yr of net shaft energy per module without any hardware modification. Relative to the deterministic optimum (12.74~MW), A gives up 1.25~GWh/yr and lowers the modelled outlet-limit exceedance by about 42 percentage points. With the additional fuel limit the plant moves from A to B (12.31~MW), which lowers the annual shaft energy by 2.33~GWh/yr and keeps a gain of 0.58~GWh/yr over the reference point.

These energy figures are gross of secondary-loop parasitic power. Optimum A raises the secondary-loop flow from 100.0 to 110.8~kg/s and the deterministic optimum raises it to 148.8~kg/s; the associated increase in circulator and air-cooler fan power is not included in $W_0$ and would reduce the net gain, most strongly for the deterministic optimum. The figures also assume that the air cooler returns the secondary CO$_2$ at its design state (45.6~$^{\circ}$C, 11~MPa) throughout the year, and therefore do not account for seasonal variation of the ambient heat sink.

Taken together, the deterministic optimum, the robust optima and the independent runs show that an optimum placed on an active limit is exceeded in about half of the realizations, that including the uncertainty in the search moves the design back at a price of 0.68 efficiency points, of which 0.57 are due to the physical parameters, and that a gain of 1.19 points over the reference setting remains.

\FloatBarrier

\begin{table}[tbp]\centering\small
\caption{\rev{Requirement scenarios used in the results. The fuel and cladding levels of the reference point are its 95th-percentile peaks in the 128-sample inner loop, in which the requirements were set; the 4096-sample re-evaluation gives 1113.9 and 781.1~$^\circ$C.}}\label{tab:scen}
{\color{blue}\fitbox{\begin{tabular}{lllll}\toprule
Scenario & $L_{\rm out}$ ($^\circ$C) & $L_{\rm fuel}$ ($^\circ$C) & $L_{\rm clad}$ ($^\circ$C) & Used in\\\midrule
A (outlet) & 650 & -- & -- & Tables~\ref{tab:sel}, \ref{tab:ridge}\\
B (outlet + fuel) & 650 & 1112.4 (reference level) & -- & Table~\ref{tab:sel}, Section~\ref{sec:voi}\\
Reference cladding level & 650 & 1112.4 & 779.6 (reference level) & Section~\ref{sec:regimes}\\
Governing-limit map & 640--668 & 1080--1170 & none or 785 & Fig.~\ref{fig:regimes}\\
Cladding path of the EVPPI & 650 & -- & down to 782 & Fig.~\ref{fig:voi}b, Section~\ref{sec:voi}\\
\bottomrule\end{tabular}}}\end{table}

\subsection{The governing limit changes across requirement space, and shadow prices value each kelvin of it}\label{sec:regimes}
Because no lever lowers the outlet and fuel peak temperatures together (Section~\ref{sec:operating_maps}), a second thermal limit moves the optimal operating point. Imposing a fuel-temperature limit at the level of the reference point together with the 650~$^\circ$C outlet limit moves the robust optimum from A to B: the secondary-loop flow falls from 110.8 to 103.0~kg/s and the speed from 0.999 to 0.988, and the inlet pressure rises from 7.68 to 7.89~MPa to keep the outlet peak at its limit. In the 4096-sample evaluation this lowers the 95th-percentile fuel peak by about $6~^\circ$C, to $1113.8~^\circ$C against $1113.9~^\circ$C at the reference point, at a cost of 0.46 efficiency points (from 35.03\% to 34.57\%, still 0.73 points above the reference setting). At B the outlet exceedance is 5.8\% and the probability of exceeding either the outlet or the fuel limit is 11.4\% (Table~\ref{tab:sel}), which shows the difference between individual requirements and a joint one.

\begin{figure}[t!]\centering
\includegraphics[width=\linewidth]{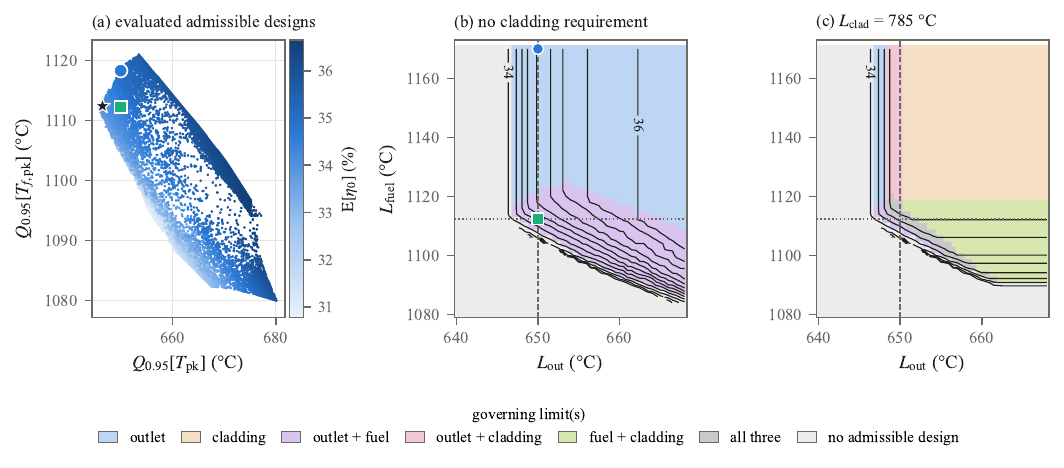}
\caption{Governing-limit map. (a) Admissible designs evaluated by the three-objective NSGA-II in the space of the 95th-percentile outlet and fuel peak temperatures, coloured by mean efficiency (star: reference point; circle: optimum A; square: optimum B). (b,c) Requirement space $(L_{\rm out},L_{\rm fuel})$ coloured by the governing requirement, with contours of the best robust efficiency $\eta^*$ (\%), (b) without and (c) with a cladding temperature requirement of 785~$^\circ$C. Dashed: $L_{\rm out}=650~^\circ$C; dotted: the reference point's 95th-percentile fuel peak.}\label{fig:regimes}
\end{figure}

Screening the archive extends this result to the whole requirement space (Fig.~\ref{fig:regimes}). Panel (a) shows the admissible designs in $(Q_{0.95}[T_{\rm pk}], Q_{0.95}[T_{f,\rm pk}])$ space coloured by mean efficiency: designs with a low outlet peak temperature have a high fuel peak temperature and vice versa. Panels (b) and (c) partition $(L_{\rm out}, L_{\rm fuel})$ space by governing requirement. Within the mapped window ($\textbf{[640]} \le L_{\mathrm{out}} \le \textbf{[665]}~^{\circ}$C, $\textbf{[1070]} \le L_{\mathrm{fuel}} \le \textbf{[1165]}~^{\circ}$C), and without a cladding temperature limit (panel b), the outlet temperature limit governs alone over 43\% of the area, the outlet and fuel temperature limits govern jointly over 17\%, and 40\% admits no design within $\mathcal{D}$. These fractions depend on the window and serve only to indicate the relative extent of each regime.

\begin{table}[t!]\centering\small
\caption{Robust optimum as the outlet temperature limit is relaxed, without fuel or cladding temperature limits (read from the archive; statistics re-evaluated with 4096 samples of the full uncertainty). The row at 650~$^\circ$C is optimum A.}\label{tab:ridge}
\fitbox{\begin{tabular}{rrrrrrrrr}\toprule
$L_{\rm out}$ & $\omega$ & $\dot m_2$ & $p_{\rm in}$ & $\E[\eta_0]$ & $\E[W_0]$ & $Q_{0.95}[P_0]$ & $Q_{0.95}[T_{f,\rm pk}]$ & $Q_{0.95}[T_{w,\rm pk}]$\\
($^\circ$C) & & (kg/s) & (MPa) & (\%) & (MW) & (MW) & ($^\circ$C) & ($^\circ$C)\\\midrule
646 & 0.936 & 109.2 & 8.73 & 33.88 & 12.19 & 36.17 & 1113.8 & 780.4\\
648 & 0.992 & 104.2 & 7.91 & 34.48 & 12.40 & 36.18 & 1115.8 & 783.9\\
650 & 0.999 & 110.8 & 7.68 & 35.03 & 12.59 & 36.17 & 1119.7 & 787.7\\
652 & 0.991 & 121.0 & 7.70 & 35.30 & 12.68 & 36.18 & 1121.1 & 790.3\\
655 & 0.984 & 148.5 & 7.65 & 35.70 & 12.72 & 35.91 & 1120.6 & 792.5\\
660 & 0.970 & 148.5 & 7.65 & 35.91 & 12.47 & 35.01 & 1115.5 & 795.8\\
665 & 0.956 & 148.5 & 7.65 & 36.11 & 12.20 & 34.07 & 1110.3 & 799.2\\
670 & 0.940 & 148.5 & 7.65 & 36.35 & 11.91 & 33.03 & 1104.3 & 802.9\\
675 & 0.922 & 144.9 & 7.65 & 36.65 & 11.59 & 31.87 & 1097.3 & 807.1\\
\bottomrule\end{tabular}}\end{table}

Table~\ref{tab:ridge} follows the optimum as the outlet temperature limit is relaxed without a fuel or cladding temperature limit. Up to 652~$^\circ$C the rated-power requirement is active together with the outlet requirement. From 648~$^\circ$C the optimizer uses the relaxation to lower the inlet pressure and to raise the secondary flow, and the fuel peak temperature rises with the efficiency, to 1121~$^\circ$C at 652~$^\circ$C. At 646~$^\circ$C the optimum lies on a different branch with reduced speed and high inlet pressure. From 655~$^\circ$C the secondary flow and the inlet pressure are at the edge of the decision domain, and further efficiency is gained only by lowering the speed. The fuel peak temperature then falls, and so do the initial power and the net shaft power (to 31.9 and 11.6~MW at 675~$^\circ$C), so this part of the front gains efficiency at the expense of output. For a capital-intensive microreactor whose revenue scales primarily with delivered electrical energy rather than fuel consumption, an operator in this high-$L_{\rm out}$ regime would therefore maximize $\E_{\mathbf z}[W_0]$ directly rather than trading output for efficiency. \rev{Re-screening the same archive with $\E_{\mathbf z}[W_0]$ as the objective returns exactly the efficiency-optimal operating points for every outlet requirement up to 652~$^\circ$C, including A, and also for B. The two objectives separate only from 655~$^\circ$C, where the power-optimal point stays at $\omega=0.988$, $\dot m_2=148.5$~kg/s and $p_{\rm in}=7.65$~MPa with $\E[W_0]=12.79$~MW and $\E[\eta_0]=35.62$\%. The choice of objective therefore leaves the operating points A and B, and the conclusions drawn from them, unchanged.}

A fuel temperature limit starts to govern when it falls below the fuel peak temperature of this optimum. It never governs on its own in the mapped range, because lowering the speed or the inlet pressure raises the efficiency and lowers the fuel peak temperature at the same time (see Table~\ref{tab:levers}), so the optimizer uses these two levers until the outlet requirement is active. The cladding peak temperature rises monotonically with the outlet temperature limit, so a cladding temperature limit acts like a stricter outlet temperature limit that also carries the fuel-side heat-transfer uncertainty.

The shadow prices give the value of each kelvin of a limit. At A, relaxing the outlet temperature limit is worth 0.18 efficiency points per kelvin; at B, where both requirements govern, the outlet and fuel temperature limits have shadow prices of 0.18 and 0.11 points per kelvin. The rated-power requirement is active at A as well, with a multiplier of 0.56 points per megawatt (see \ref{sec:conv}). Adding a cladding temperature limit at the level of the reference point (779.6~$^\circ$C in the 128-sample inner loop; 781.1~$^\circ$C in the 4096-sample evaluation of Table~\ref{tab:sel}\rev{; Table~\ref{tab:scen} lists all requirement scenarios}) to the outlet and fuel temperature limits moves the optimum to $\omega=0.949$ and $p_{\rm in}=8.54$~MPa and leaves a best robust efficiency of 33.96\%, 0.12 points above the reference. The gain from operating-point optimization therefore ranges from 0.1 to 1.2 efficiency points across the explored requirement space. Varying the pressure limit between 22.5 and 24.0~MPa (for $L_{\rm out}\ge 648~^\circ$C) changes the optimal efficiency by at most 0.02 points, so the pressure limit does not govern. Since the governing limit changes across requirement space, the value of each measurement is evaluated under each governing limit in the next subsection.

\subsection{The governing limit, and not the variance share, decides which parameter to measure first}\label{sec:voi}\label{sec:cond}
\begin{figure}[t!]\centering
\includegraphics[width=\linewidth]{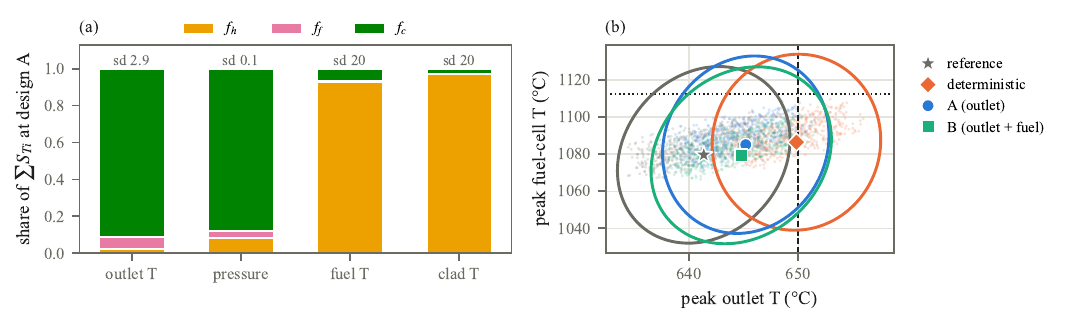}
\caption{(a) Shares of the conditional total Sobol indices of $f_h$, $f_f$, $f_c$ at optimum A (numbers: conditional standard deviation); (b) joint scatter of outlet and fuel peak temperatures over the full uncertainty at the reference point, the deterministic optimum and optima A and B.}\label{fig:cond}
\end{figure}

Variance-based sensitivity analysis alone can misdirect experimental effort, because the parameter that causes the largest spread is not necessarily the parameter that affects the operating decision. Figure~\ref{fig:cond} shows the conditional variance structure at the robust optimum A. The coolant feedback coefficient $f_c$ accounts for 91\% and 88\% of the summed total indices of the outlet-temperature and pressure peaks, whereas the film multiplier $f_h$ accounts for 93\% and 97\% of those of the fuel and cladding temperature peaks. The fuel-side spreads are nearly seven times wider than the coolant-side spread ($\sigma = 19.5$ and $19.9~^\circ$C against $2.9~^\circ$C for the outlet peak temperature), and the outlet and fuel peak temperatures are almost uncorrelated at A (correlation $0.10$). The same holds at B and at the reference point (global and time-resolved indices are given in \ref{app:extra}). By response variance alone, heat-transfer testing would always come first.

\begin{figure}[t!]\centering
\includegraphics[width=\linewidth]{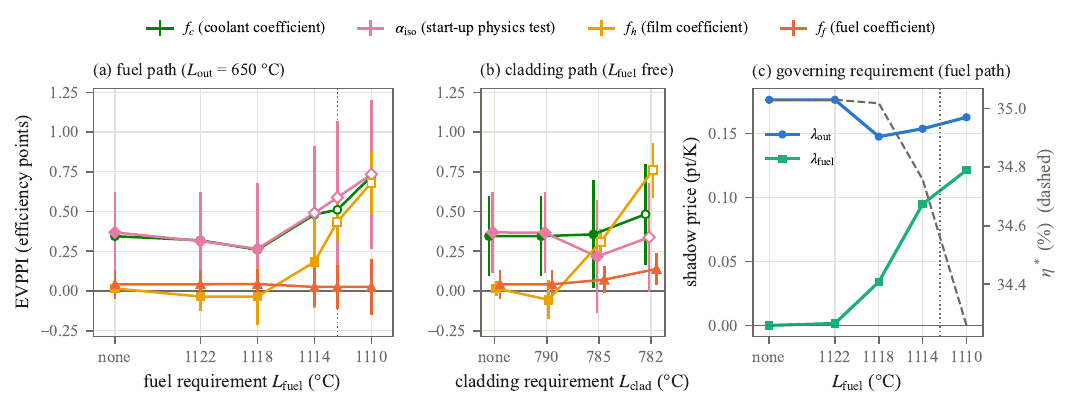}
\caption{Value of measurement under different governing limits. (a) Efficiency gain $\mathrm{EVPPI}^{\rev{\rm c}}_\theta$ for $f_c$, the start-up isothermal temperature coefficient $\alpha_{\rm iso}$, $f_h$ and $f_f$ at $L_{\rm out}=650~^\circ$C as the fuel temperature limit is tightened; (b) the same with the fuel peak temperature free to vary as the cladding temperature limit is tightened (``none'': no cladding requirement, design A). Bars show $\pm2\,\mathrm{SD}/\sqrt{10}$ across the ten deterministic outcome strata, reflecting the dispersion of the post-measurement decision across measurement outcomes (a conservative upper bound on quadrature error rather than an i.i.d.\ sampling standard error). Hollow markers indicate regimes where one or two unfavourable strata admit no feasible operating point within $\mathcal D$ ($p_{\rm inf}=10\text{--}20\%$); those strata are counted at zero in $\mathrm{EVPPI}^{\rev{\rm c}}_\theta$ and tracked separately via $p_{\rm inf}$. (c) Shadow prices of the outlet and fuel temperature limits alongside the best robust efficiency (dashed, right axis) along the fuel path ($\lambda_{\rm fuel}$ ends at $L_{\rm fuel}=1112\,^\circ$C where the lower central-difference stencil becomes infeasible). Dotted vertical lines: reference fuel temperature threshold.}\label{fig:voi}
\end{figure}

The value of information gives a different ranking: a measurement has operational value only to the extent that it allows the operator to move closer to a \emph{governing} limit. Figure~\ref{fig:voi} follows the value of each measurement along two paths starting from A: tightening the fuel temperature limit at $L_{\rm out}=650~^\circ$C (panel a) and tightening the cladding temperature limit with the fuel peak temperature free to vary (panel b). When the outlet temperature limit governs alone at A, knowing the coolant coefficient $f_c$ or the start-up isothermal temperature coefficient $\alpha_{\rm iso}$ is worth 0.34 or 0.37 efficiency points, whereas perfect heat-transfer information ($f_h$) is worth 0.02 points, although $f_h$ explains over 93\% of the fuel and cladding temperature variance.

As soon as a fuel-side requirement governs, the ranking changes. Along the fuel path the value of heat-transfer information rises from 0.02 points to 0.44 points at B and 0.68 points at $L_{\rm fuel}=1110~^\circ$C, comparable to $f_c$ (0.51 points) and $\alpha_{\rm iso}$ (0.59 points) at B, where both limits govern. \rev{Repeating the stratified evaluation at B with five independently scrambled conditional samples changes $\mathrm{EVPPI}^{\rm c}_{f_h}$, $\mathrm{EVPPI}^{\rm c}_{f_c}$ and $\mathrm{EVPPI}^{\rm c}_{\alpha_{\rm iso}}$ by at most 0.06, 0.11 and 0.08 points, respectively, and $f_c$ remains more valuable than $f_h$ in every repetition.} Under a governing cladding temperature limit of 782~$^\circ$C, $f_h$ comes first at 0.76 efficiency points, more than twice the value of $\alpha_{\rm iso}$ (0.34 points) and above $f_c$ (0.48 points). Along both paths, resolving the Doppler coefficient is worth at most 0.14 points. This low value partly reflects the narrow prior assumed for $f_f$ (spanning only $\pm 4\%$ ($0.479\pm 0.07$~pcm/K)); a wider prior would give the Doppler coefficient a larger share of the fuel-side uncertainty and could raise its value. Joint perfect information about all three parameters is worth 0.51 points at A and 1.42 points at B, a reference value for the gain from commissioning tests. Panel (c) of Fig.~\ref{fig:voi} explains the change of ranking: the value of $f_h$ rises where the shadow price of the fuel temperature limit becomes positive. Where the fuel temperature limit first becomes active, $\mathrm{EVPPI}^{\rev{\rm c}}_{f_h}$ is $-0.04$ points, because bringing the lowest heat-transfer decile into conditional compliance costs about 0.5 points in that decile, more than the gain in the other strata. Once the fuel temperature limit tightens further to B (hollow markers, $p_{\rm inf}=10\%$), that lowest decile admits no feasible operating point within $\mathcal D$ and shifts from the efficiency-gain average into $p_{\rm inf}$; the step from $-0.04$ to $0.44$ points therefore combines larger gains across the nine admissible deciles with the removal of the $-0.5$-point backoff from the tenth decile. Because the ten strata are deterministic quantiles of the prior, the plotted $\mathrm{SD}/\sqrt{10}$ bars (up to 0.25 points for the coefficient measurements) primarily reflect systematic dispersion between favourable and unfavourable realizations rather than i.i.d.\ Monte Carlo error; nonetheless, because $f_c$ and $f_h$ lie close together at B (0.51 versus 0.44 points) with substantial stratum-to-stratum dispersion, their relative order under a joint outlet--fuel temperature limit is close, whereas the regime-driven change in measurement priority is robust.

Table~\ref{tab:prior} shows that the rise in the value of heat-transfer information once a fuel-side limit governs does not depend on the uniform reference prior. For triangular, truncated-normal and half-width priors, heat-transfer information is worth at most 0.04 points while the outlet temperature limit governs, against 0.19--0.34 points for the coolant coefficient. When the fuel temperature limit is set, for each prior, to the reference point's own 95th-percentile fuel peak temperature, the value of $f_h$ rises to 0.24--0.44 points. The order of $f_h$ and $f_c$ in this jointly governed regime does depend on the prior: $f_c$ comes first under the uniform and triangular priors, the two are equal under the truncated-normal prior, and $f_h$ comes first under the half-width prior. At a fixed 1112.4~$^{\circ}$C limit, the value of $f_h$ stays at or below 0.04 points for the narrower priors, because that limit is then not active. The prior therefore sets the size of each value and, where two values are close, their order; whether a fuel-side limit governs under the prevailing uncertainty decides whether heat-transfer information has any operational value at all.

\begin{table}[t!]\centering\small
\caption{Prior sensitivity of the value of perfect information (efficiency points). Outlet-temperature-governed: $L_{\rm out}=650~^\circ$C only. Fuel-temperature-governed: in addition, the fuel temperature requirement equals the reference point's 95th-percentile fuel peak temperature under the same prior. Triangular and truncated-normal priors share the support of the uniform prior; the last row halves the width of every range.}\label{tab:prior}
\fitbox{\begin{tabular}{lrrrrr}\toprule
 & \multicolumn{2}{c}{Outlet-governed} & \multicolumn{3}{c}{Outlet and fuel governed}\\\cmidrule(lr){2-3}\cmidrule(lr){4-6}
Prior & $f_h$ & $f_c$ & $L_{\rm fuel}$ ($^\circ$C) & $f_h$ & $f_c$\\\midrule
uniform (reference) & 0.02 & 0.34 & 1112.4 & 0.44 & 0.51\\
triangular & 0.02 & 0.25 & 1102.4 & 0.24 & 0.37\\
truncated normal ($\sigma$ = range/6) & 0.03 & 0.20 & 1096.0 & 0.25 & 0.25\\
uniform, half width & 0.04 & 0.19 & 1092.2 & 0.26 & 0.17\\
\bottomrule\end{tabular}}\end{table}

Besides the efficiency gain, the analysis shows where the residual risk lies. With the pre-measurement operating point held fixed, the exceedance probability differs strongly between measurement strata. At B, the lowest decile of $f_h$ has a 48\% conditional probability of exceeding the fuel temperature limit; it contributes 4.8 percentage points of the overall fuel-limit exceedance and admits no compliant operating point within the decision domain. Under a 785~$^{\circ}$C cladding temperature limit, the same decile has a 50\% conditional exceedance probability at the fixed setting. Because $f_h$ is epistemic, this decile does not represent a tenth of a fleet: it is a 10\% probability that the plant (or, since correlation uncertainty is shared by every module, the design) has very little margin at the common operating point. A heat-transfer measurement is therefore worth up to 0.76 efficiency points when its outcome is favourable, and when its outcome is unfavourable it reveals, before operation, that derating or a design change is needed.

To express measurement values on an illustrative energy scale, one efficiency point at constant rated thermal power (36.18\,MW$_{\rm th}$) and 8,322 full-load hours corresponds to 3.01\,GWh/yr of shaft energy. On this rated-power basis, a start-up test of the temperature coefficient under an outlet temperature limit (0.37 points) corresponds to a rated-power equivalent of 1.11\,GWh/yr, and heat-transfer data under a cladding temperature limit (0.76 points) to 2.29\,GWh/yr across admissible outcomes. Because actual shaft power scales with $P_0$, this conversion closely reflects delivered shaft energy when the rated-power constraint remains active (as near optimum A), whereas it acts as a rated-power upper-bound equivalent in regimes where fuel or cladding temperature constraints reduce $P_0$ below $P_{\rm rated}$ (as seen in the comparison between A and B in Table~\ref{tab:sel}). For a remote microgrid, the gross annual revenue value scales as $v_{\rm marg}\Delta E_{\rm del}$, where $\Delta E_{\rm del}$ is incremental delivered electricity and $v_{\rm marg}$ is the displaced marginal generation cost. At an illustrative US\$100/MWh, each delivered GWh/yr is worth US\$100,000/yr. Site-specific net benefit further accounts for shaft-to-electric conversion, auxiliary loads, load-displacement fraction, and the cost and precision of the chosen test.

Overall, the value of a measurement follows the governing limit and not the variance share: the film coefficient explains over 93\% of the fuel and cladding peak temperature variance but is worth 0.02 efficiency points while the outlet temperature limit governs and up to 0.76 points once a cladding temperature limit governs. The lowest decile of heat-transfer outcomes carries 4.8 percentage points of the fuel-temperature-limit exceedance at optimum B.

\subsection{Limitations}
The quantitative results rest on several modeling choices. (i) A single unprotected reactivity insertion is analyzed; other initiating events may change which limit governs. (ii) The control devices are held at their reference position, so the initial power is a response of the operating point rather than being held at its rated value by reactivity control. (iii) Fission power is distributed uniformly over ten axial cells and the reported fuel and cladding peaks are cell averages, so their absolute values are below hot-channel values; for this reason the fuel and cladding limits are expressed relative to the reference point. (iv) The air cooler and the secondary-loop parasitic power are not modelled. (v) The transient model is benchmarked against two other codes rather than against experimental data, which do not yet exist for this reactor type. (vi) Each limit is enforced individually at the 95\% level, so the joint exceedance probability is larger. (vii) The epistemic priors are uniform with bounded support, which makes high reliability levels comparatively cheap. The two structural results---that a deterministic optimum on an active limit is exceeded in about half of the realizations, and that the value of a measurement follows the governing limit---do not depend on these choices; the numerical values do.

\FloatBarrier

\section{Conclusions}\label{sec:concl}
A framework was developed to decide where a safety-constrained energy system should operate under epistemic uncertainty and which physical parameter should be measured first. It combines a joint design and emulators of the complete transient (PCA--GPR and ARD-GP), a nested multi-objective robust optimization (NSGA-II with inner propagation of parameter, control and emulator uncertainty), shadow prices of the limits, a value-of-information analysis with conditional reliability requirements, and independent system-code verification, and it was demonstrated on a direct-cycle S-CO$_2$ micro modular reactor under an unprotected reactivity insertion, using 128 benchmarked Flownex SE/point-kinetics transients and $1.5\times10^7$ surrogate evaluations. The PCA--GPR and ARD-GP emulators reproduce complete histories within 0.7\% NRMSE and every accident peak with $R^2\ge0.993$. Fifteen independent Flownex SE runs at the selected optima agree with them to within 1.23~$^\circ$C in the outlet peak temperature and 0.037 points in efficiency, and repeated searches agree within 0.02 efficiency points.

At the 650~$^\circ$C outlet temperature limit, the deterministic optimum lies on the limit and exceeds it in 48.0\% of realizations, whereas the robust optimum exceeds it in 6.3\% and still gains 1.19 efficiency points and 0.35~MW of mean net shaft power (2.91~GWh/yr at 8,322 full-load hours) over the reference setting. It gives up 1.25~GWh/yr relative to the deterministic optimum, and uncertainty in the physical parameters accounts for 0.57 of the 0.68 points of this price of robustness. \rev{A bounding analysis with the same uncertainty ranges finds no admissible operating point at this limit, because the outlet and rated-power requirements cannot both be met at their individual worst cases; even at a limit relaxed to 653~$^\circ$C it reaches 0.81 points less than the robust optimum.} These probabilities refer to the outlet temperature limit alone: the probability of exceeding either the outlet or the fuel temperature limit is 17.0\% at the robust optimum and 11.4\% once the fuel requirement is added, against 6.4\% at the reference setting. Each of the three operating levers moves the outlet and fuel peak temperatures in opposite directions, so no lever lowers both. Across the explored requirement space, the outlet temperature limit governs alone at moderate fuel limits, the outlet and fuel temperature limits govern jointly as the fuel limit tightens (shadow prices 0.18 and 0.11~pt/K at B), and a cladding temperature limit takes over when it is imposed; the gain over the reference setting ranges accordingly from 0.1 to 1.2 efficiency points.

Variance shares do not rank experiments correctly. The film coefficient accounts for over 93\% of the fuel-peak and cladding-peak temperature variance, but it is worth 0.02 points while the outlet temperature limit governs, where a start-up test of the temperature coefficient is worth 0.37 points (1.11~GWh/yr at rated thermal power). When a fuel or cladding temperature limit governs, the heat-transfer information is worth up to 0.76 points (up to 2.29~GWh/yr on a rated-power basis) and identifies the lowest heat-transfer decile, which has a 48--50\% conditional exceedance probability and carries 4.8 percentage points of the fuel-temperature-limit exceedance at B. The rise in the value of heat-transfer information once a fuel-side limit governs holds for all priors tested, although the order of $f_h$ and $f_c$ under a joint outlet--fuel temperature limit depends on the prior.

Two results follow from the structure of the problem and hold beyond this reactor under the conditions of Section~\ref{sec:general}: a deterministic optimum on an active limit exposes about half of the realizations to exceeding it, and the value of a measurement follows the governing limit and not the variance share, whereas the numbers belong to this plant and this event. Future work will extend the framework to several initiating events (loss of flow, loss of heat sink and overcooling), to joint reliability requirements, to hot-spot temperatures, to the air cooler and its parasitic power, and to a sequential design in which the value of information selects the next system-code runs. In summary, the framework gives the designer of a safety-constrained energy system a verified way to choose the operating point and the next measurement from one quantified analysis, expressed in the output that the plant delivers.

\section*{CRediT authorship contribution statement}
\textbf{Zikang Yao:} Conceptualization, Methodology, Software, Investigation, Formal analysis, Visualization, Data curation, Writing -- original draft. \textbf{Eugene Yee:} Supervision, Conceptualization, Resources, Validation, Writing -- review \& editing. \textbf{Fue-Sang Lien:} Funding acquisition, Project administration, Supervision, Writing -- review \& editing.

\section*{Declaration of competing interest}
The authors declare that they have no known competing financial interests or personal relationships that could have appeared to influence the work reported in this paper.

\section*{Declaration of generative AI and AI-assisted technologies in the manuscript preparation process}
During the preparation of this work, the authors used Claude (Anthropic) in order to improve the language and readability of the manuscript. After using this tool, the authors reviewed and edited the content as needed and take full responsibility for the content of the published article.

\section*{Acknowledgments}
We acknowledge the support of the Natural Sciences and Engineering Research Council of Canada (NSERC) and the Canadian Nuclear Safety Commission (CNSC) [funding reference number ALLRP 580447-2022].

\section*{Data availability}
The joint design table, the Flownex SE outputs from the training and verification runs, and the scripts for surrogate training, optimization, value-of-information analysis, and figure generation are available from the corresponding author upon reasonable request.

\newpage
\appendix
\section{Core-model parameters}\label{app:core}
\begin{table}[htbp]\centering\small
\caption{Core-model inputs (D: from Ding et al.\ \cite{ding2022}; L: benchmark configuration \cite{li2019}; A: adopted assumption).}\label{tab:core}
\fitbox{\begin{tabular}{lrlc}\toprule
Quantity & Value & Unit & Source\\\midrule
Prompt neutron lifetime $\Lambda$ & $10^{-6}$ & s & A\\
Reference fission power & 36.18 & MW & D\\
Six-group $\beta_i$ & 2.163, 10.40, 10.53, 28.35, 13.50, 5.739 & $10^{-4}$ & D\\
Six-group $\lambda_i$ & 0.01338, 0.03242, 0.1215, 0.3095, 0.874, 2.937 & s$^{-1}$ & D\\
Nominal Doppler coefficient & $-0.479$ & pcm/K & L\\
Axial-expansion coefficient (fuel T) & $-0.255$ & pcm/K & L\\
Nominal coolant coefficient & $-0.63$ & pcm/K & L\\
Radial-expansion coefficient (inlet T) & $-0.979$ & pcm/K & L\\
Axial cells / rods & 10 / 2286 & -- & A\\
Fuel radius / gap / clad outer radius & 6.9 / 7.0 / 7.5 & mm & D\\
Active length & 1.2 & m & D\\
Effective heat-capacity factor (fuel, cladding) & 0.65 & -- & A\\
Reference film coefficient $h_{\rm ref}$ & 3000 & W\,m$^{-2}$K$^{-1}$ & A\\
External reactivity & 213 over 20--26\,s & pcm & L\\
\bottomrule\end{tabular}}\end{table}

\FloatBarrier
\newpage

\section{Supplementary validation, convergence and sensitivity analyses}\label{app:extra}

\begin{figure}[p!]\centering
\includegraphics[width=\linewidth]{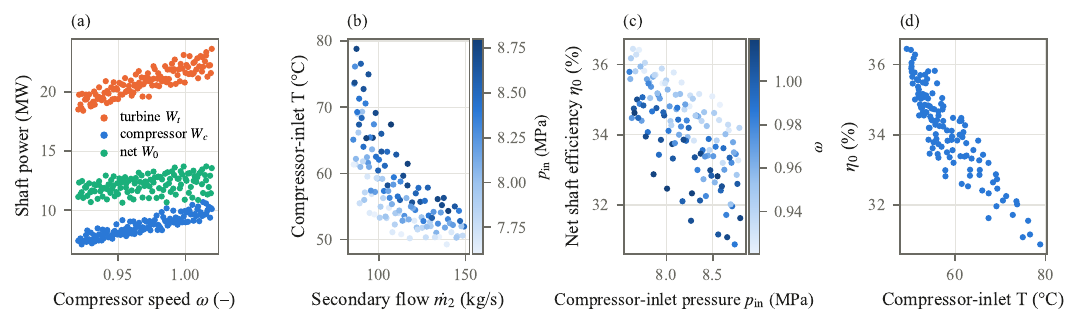}
\caption{Normal-operation mechanisms in the 128 runs: (a) turbine, compressor and net shaft power versus speed; (b) compressor-inlet temperature versus secondary flow (colour: $p_{\rm in}$); (c) efficiency versus $p_{\rm in}$ (colour: speed); (d) efficiency versus compressor-inlet temperature.}\label{fig:cycle}

\vspace{1em} %

\includegraphics[width=\linewidth]{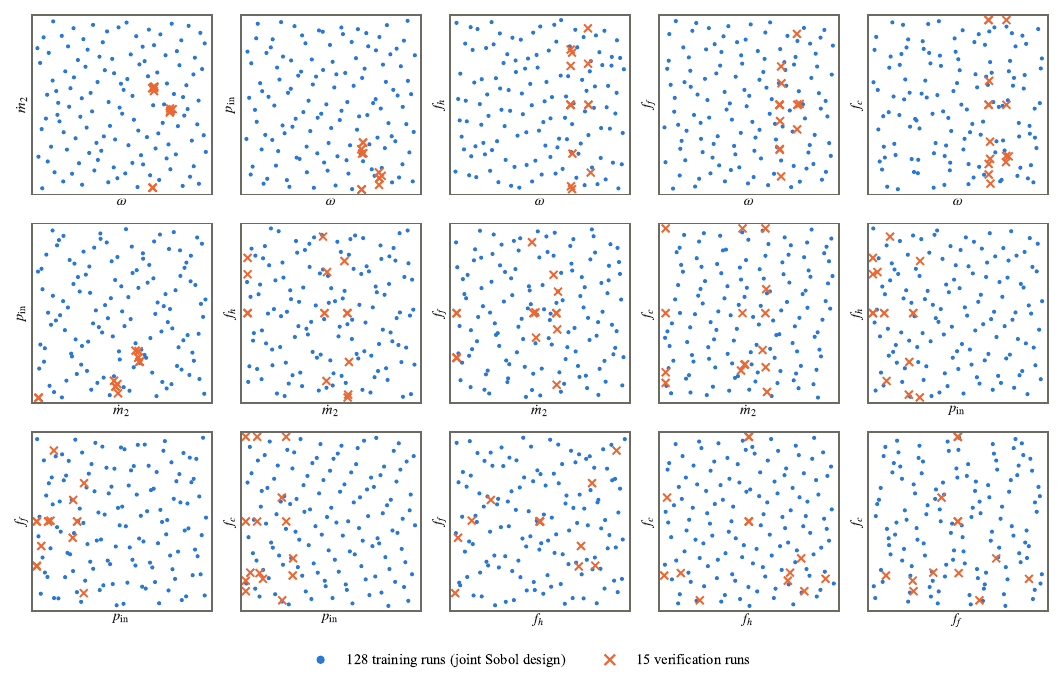}
\caption{Two-dimensional projections of the joint design in the unit cube (decisions $\omega$, $1/\dot m_2$, $p_{\rm in}$ and parameters $f_h$, $f_f$, $f_c$): the 128 training runs and the independent Flownex SE verification runs at the selected optima, none of which was used for training.}\label{fig:doe}
\end{figure}

\begin{figure}[t!]\centering
\includegraphics[width=\linewidth]{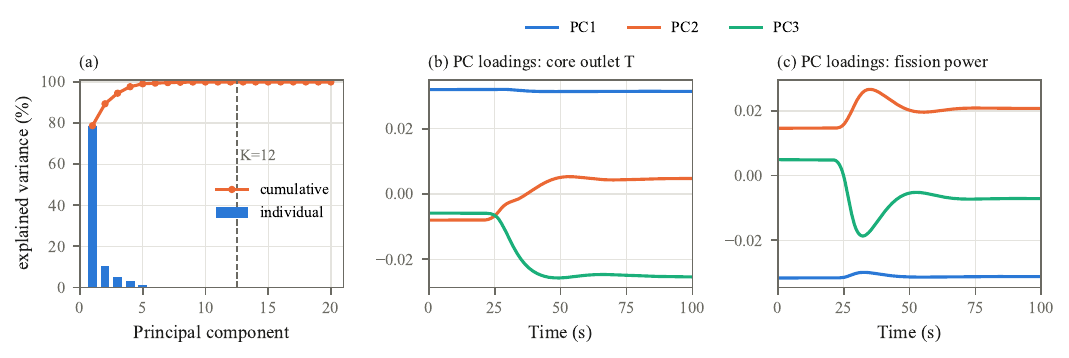}
\caption{(a) Explained variance of the standardized 1206-dimensional transient output; (b,c) loadings of the first three principal components on the outlet-temperature and power histories.}\label{fig:pca}
\end{figure}

\FloatBarrier

\subsection{Surrogate prediction accuracy}\label{sec:val}
The first principal component carries 78.7\% of the standardized variance, three components carry 94.5\%, and the retained twelve carry 99.986\% (Fig.~\ref{fig:pca}). Table~\ref{tab:val} reports response-specific errors for the prediction comparisons in Fig.~\ref{fig:val}. The held-out transient peaks have $R^2\ge0.993$. The robust search uses the response-specific validation RMSEs to represent surrogate error as described in Section~\ref{sec:mmrinst}.

\begin{table}[tbp]\centering\small
\caption{Accuracy of every emulated quantity. PCA--GP: 26 held-out test runs; ARD-GP: eight-fold cross-validation over 128 runs. NRMSE: RMSE divided by the range of the quantity in the data; ``--'': maximum error not logged separately.}\label{tab:val}
\fitbox{\begin{tabular}{llrrrr}\toprule
Quantity & Emulator & RMSE & NRMSE (\%) & $R^2$ & max.\ error\\\midrule
Fission power history & PCA-GP, test & 0.123 MW & 0.36 & 0.9994 & 0.468 MW\\
Core-inlet T history & PCA-GP, test & 0.514 $^\circ$C & 0.37 & 0.9998 & 1.58 $^\circ$C\\
Core-outlet T history & PCA-GP, test & 0.586 $^\circ$C & 0.41 & 0.9998 & 1.6 $^\circ$C\\
Net reactivity history & PCA-GP, test & 0.197 pcm & 0.11 & 1.0000 & 1.5 pcm\\
Core flow history & PCA-GP, test & 0.361 kg/s & 0.66 & 0.9986 & 1.12 kg/s\\
Compressor-discharge pressure history & PCA-GP, test & 0.0446 MPa & 0.64 & 0.9988 & 0.133 MPa\\
Peak fission power & PCA-GP, test & 0.137 MW & 1.00 & 0.9981 & 0.371 MW\\
Peak core-inlet T & PCA-GP, test & 0.635 $^\circ$C & 0.88 & 0.9986 & 1.55 $^\circ$C\\
Peak core-outlet T & PCA-GP, test & 0.675 $^\circ$C & 1.16 & 0.9966 & 1.25 $^\circ$C\\
Peak compressor-discharge pressure & PCA-GP, test & 0.0431 MPa & 0.80 & 0.9979 & 0.0899 MPa\\
Peak net reactivity & PCA-GP, test & 0.265 pcm & 1.54 & 0.9932 & 0.705 pcm\\
Minimum core flow & PCA-GP, test & 0.389 kg/s & 0.96 & 0.9979 & 1.12 kg/s\\
Initial power $P_0$ & ARD-GP, 8-fold CV & 0.018 MW & 0.17 & 0.9999 & 0.0795 MW\\
Efficiency $\eta_0$ & ARD-GP, 8-fold CV & 0.0277 points & 0.50 & 0.9995 & 0.0993 points\\
Net shaft power $W_0$ & ARD-GP, 8-fold CV & 0.0161 MW & 0.52 & 0.9995 & 0.0639 MW\\
Peak fuel-cell T & ARD-GP, 8-fold CV & 0.455 $^\circ$C & 0.40 & 0.9997 & 2.01 $^\circ$C\\
Peak clad-cell T & ARD-GP, 8-fold CV & 0.591 $^\circ$C & 0.58 & 0.9992 & 2.41 $^\circ$C\\
Compressor-inlet temperature & ARD-GP, 8-fold CV & 0.0242 $^\circ$C & 0.08 & 1.0000 & --\\
\bottomrule\end{tabular}}\end{table}

\subsection{Search stability and quantile precision}\label{sec:conv}
\begin{figure}[tbp]\centering
\includegraphics[width=\linewidth]{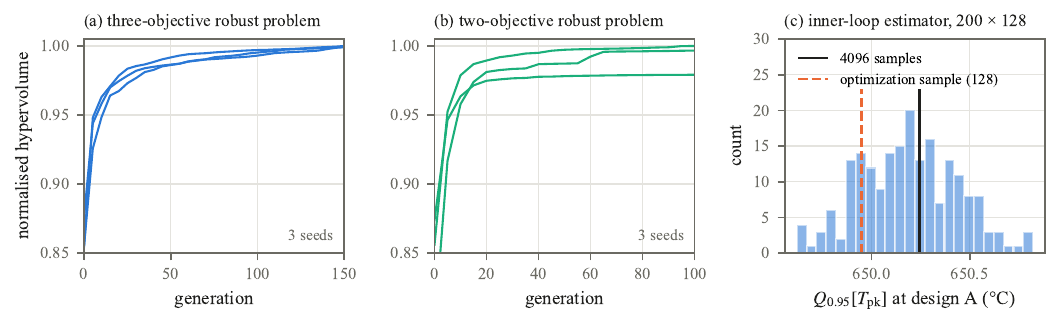}
\caption{Optimizer convergence and inner-loop accuracy: archive hypervolume against generation for (a) the three-objective and (b) the two-objective robust problems (three seeds each); (c) distribution of the 128-sample estimate of $Q_{0.95}[T_{\rm pk}]$ at optimum A over 200 independent sample sets.}\label{fig:conv}
\end{figure}

The hypervolumes of the three three-objective archives are within 0.9\% of their final values at generation 75 and agree to 0.09\% at the end of the runs (Fig.~\ref{fig:conv}). Across seeds the outlet-governed optima span 0.02 efficiency points and the five deterministic optima agree to 0.002 points. At the robust optimum with parameter uncertainty alone, the finite-difference Karush--Kuhn--Tucker stationarity residual is 0.02\%, with the outlet peak temperature and initial power active in that calculation. At A, the same two requirements are active, and the finite-difference gradients of Table~\ref{tab:levers} give \rev{Karush--Kuhn--Tucker} multipliers of 0.17 points per kelvin of outlet temperature limit \rev{(the archive central difference of Section~\ref{sec:regimes} gives 0.18)} and 0.56 points per megawatt of rated power (stationarity residual 0.6\%). Repeating the search with an independent uncertainty sample of size 256 returns the same selected operating point. At A, the standard deviation of the outlet temperature quantile estimated across 200 independent 128-sample sets is 0.25~$^\circ$C. The 4096-sample reevaluation is reported in Section~\ref{sec:detrob}.

\subsection{Global and time-resolved sensitivity}
\begin{figure}[t!]\centering
\includegraphics[width=\linewidth]{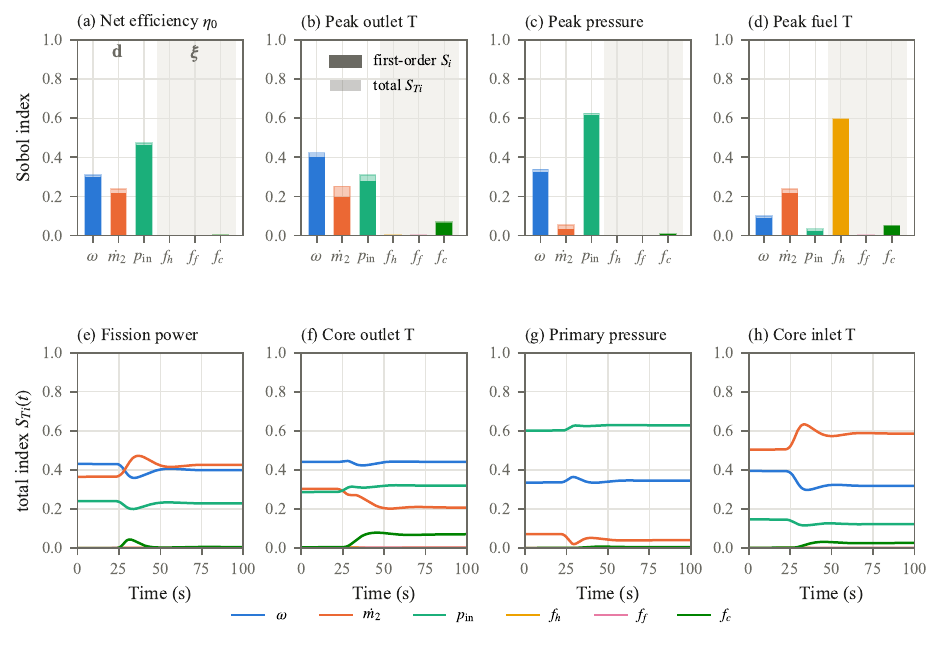}
\caption{(a--d) First-order (solid) and total (light) Sobol indices of scalar responses; the grey background marks the uncertain parameters. (e--h) Time-resolved total indices of the transient histories; the 213\,pcm reactivity ramp is inserted between 20 and 26\,s.}\label{fig:sobol}
\end{figure}

Across the six-dimensional design and parameter space, the operating variables carry essentially all of the summed total indices of the efficiency (inlet pressure 0.47, speed 0.31 and secondary flow 0.24), 93\% of those of the outlet peak temperature and 99\% of those of the pressure peak (Fig.~\ref{fig:sobol}, Table~\ref{tab:sobol}). For the fuel peak temperature, the film multiplier has a total index of 0.59 and ranks above each operating variable. The time-resolved coolant-coefficient total index for outlet temperature rises from 0.005 to 0.07 following the insertion as feedback develops. These global indices include variation between operating points as well as variation due to uncertain parameters. Section~\ref{sec:cond} reports the sensitivity to parameters at a fixed point.

\begin{table}[htbp]\centering\small
\caption{Global Sobol total indices $S_{Ti}$ over the six-dimensional box (first-order indices differ by less than 0.06).}\label{tab:sobol}
\fitbox{\begin{tabular}{lrrrrrr}\toprule
Response & $\omega$ & $\dot m_2$ & $p_{\rm in}$ & $f_h$ & $f_f$ & $f_c$\\\midrule
Efficiency $\eta_0$ & 0.309 & 0.239 & 0.474 & 0.000 & 0.000 & 0.001\\
Outlet-temperature peak & 0.424 & 0.251 & 0.310 & 0.002 & 0.003 & 0.068\\
Pressure peak & 0.338 & 0.052 & 0.625 & 0.000 & 0.000 & 0.007\\
Fuel-cell peak & 0.100 & 0.238 & 0.035 & 0.594 & 0.002 & 0.051\\
\bottomrule\end{tabular}}\end{table}

\clearpage

\section{Optimizer settings and computational budget}\label{app:settings}
For the main robust search, the inner loop uses $N_z=128$ draws from a six-dimensional scrambled Sobol sequence for the physical parameters $\xib$ and control errors $\mathbf e$ (Table~\ref{tab:settings}). Independent standard-normal draws, scaled by the validation RMSEs, represent the surrogate response errors. Each draw evaluates the surrogate at the settings perturbed by $\mathbf e$. The same uncertainty sample is reused across candidates in a search to reduce variability in the comparisons, yielding a sample-average approximation \cite{kleywegt2002}.

\begin{table}[htbp]\centering\small
\caption{NSGA-II settings and budgets of the optimization problems (each robust evaluation propagates the full inner sample).}\label{tab:settings}
\fitbox{\begin{tabular}{lrrrrl}\toprule
Problem & Objectives & Population & Generations & Seeds & Inner sample\\\midrule
Robust, full uncertainty (main) & 3 & 200 & 150 & 3 & 128 ($\xib$, $\mathbf e$, $\bm\varepsilon$)\\
Robust, full uncertainty & 2 & 100 & 100 & 3 & 128 ($\xib$, $\mathbf e$, $\bm\varepsilon$)\\
Ablations (no emulator error / no control error) & 2 & 100 & 100 & 2 each & 128\\
Robust, parameters only, $\alpha=0.90/0.95/0.99$ & 2 & 100 & 100 & 3/5/3 & 128 ($\xib$)\\
Robust, parameters only, $p_{\rm lim}=22.5/23/24$\,MPa & 2 & 100 & 100 & 3 each & 128 ($\xib$)\\
Robust, independent inner sample & 2 & 100 & 100 & 2 & 256 ($\xib$)\\
Deterministic & 2 & 100 & 100 & 5 & nominal $\xib_0$\\
EVPPI sub-problems & 1 & 32--36 & 36--40 & -- & 64 per outcome, 640 jointly\\\midrule
\multicolumn{6}{l}{Operators: binary tournament (rank, crowding), SBX ($\eta_c=15$, $p_c=0.9$), polynomial mutation ($\eta_m=20$, $p_m=1/3$),}\\
\multicolumn{6}{l}{constrained domination with normalized total violation; initial population by Latin hypercube.}\\
\bottomrule\end{tabular}}\end{table}

\end{document}